\documentclass[twocolumn]{aastex701} %linenumbers

\usepackage{amsmath}
\usepackage{chemformula}
\begin{document}

\title{The Role of Ice Composition and Temperature in CO$_2$ Segregation under Astrophysical Conditions}

\author[0000-0002-9889-3921]{Michelle R. Brann}
\affiliation{Center for Astrophysics | Harvard $\&$ Smithsonian, 60 Garden Street, Cambridge, MA 02138, USA}
\email{michelle.brann@cfa.harvard.edu}

\author[0000-0003-2761-4312]{Mahesh Rajappan}
\affiliation{Center for Astrophysics | Harvard $\&$ Smithsonian, 60 Garden Street, Cambridge, MA 02138, USA}
\email{mrajappan@cfa.harvard.edu }

\author[0000-0001-8798-1347]{Karin I. Öberg}
\affiliation{Center for Astrophysics | Harvard $\&$ Smithsonian, 60 Garden Street, Cambridge, MA 02138, USA}
\email{koberg@cfa.harvard.edu}

\begin{abstract}
Interstellar ice mantles in dense clouds, protostellar envelopes, and protoplanetary disks are dominated by H$_2$O with substantial contributions from CO$_2$, CO, and other volatile species. CO$_2$ can exist in both mixed and relatively pure ice environments, with the presence of pure CO$_2$ ice frequently used to infer ice thermal processing resulting in ice segregation and distillation. To better constrain the impact of ice thermal processing on the subsequent ice composition, we investigate CO$_2$ segregation from H$_2$O-rich ices by thermally annealing mixed molecular ices under ultrahigh vacuum conditions and monitoring their evolution with in situ infrared spectroscopy. We find that segregation is strongly controlled by both ice composition and temperature: the segregated fraction increases steeply with the initial CO$_2$:H$_2$O ratio, CO enhances segregation in CO$_2$-poor ternary mixtures, and segregation increases sharply between 63 and 68 K before reaching a plateau. This behavior is captured by a composition-dependent model that combines a binary CO$_2$:H$_2$O segregation baseline with a saturating volatile-driven enhancement term. These results demonstrate that the amount of pure CO$_2$ ice from ice segregation reflects the combined effects of thermal history, initial CO$_2$ abundance, and volatile matrix composition. As a consequence, the absence of pure CO$_2$ along a given line of sight does not on its own rule out thermal processing if the ice composition disfavors it. More generally, these multivariate ice experiments and accompanying analytical model are key to both predict the thermal ice evolution and to provide an interpretative key for observed ice spectra.

\end{abstract}

% \keywords{\uat{Astrochemistry}{75} --- \uat{Laboratory astrophysics(2004)} --- \uat{Chemical abundances (224)}}

\section{Introduction} \label{sec:intro}

Interstellar ice mantles are commonly found in dense molecular clouds and star-forming regions, forming on the surfaces of dust grains at low temperatures and pressures. These ice mantles are H$_2$O-dominated, with CO$_2$ and CO as additional major components \citep{boogert_observations_2015, pontoppidan_c2d_2008}. Based on both observations and theory \citep{garrod_formation_2022, herbst_complex_2009}, the ice mantles form chemically distinct layers, with an early H$_2$O-rich component followed by CO-rich and CO$_2$-bearing layers that accumulate later during cloud evolution \citep{boogert_observations_2015}. CO$_2$ resides in both H$_2$O-rich (polar) and more CO-rich (apolar) ice environments \citep{pontoppidan_c2d_2008}. Along lines of sight toward protostars, where cloud material has been heated, observations reveal an additional spectral component attributed to pure CO$_2$ ice \citep{gerakinesObservationsSolidCarbon1999,jorgensen_astrochemistry_2020}. 

Given the initial interstellar ice mantle composition, pure CO$_2$ domains can form by CO distillation from apolar CO:CO$_2$ ice environments between 20--50 K and by CO$_2$ segregation from polar CO$_2$:H$_2$O ice environments between 50--90 K.\citep{broekhuizen_infrared_2006, pontoppidan_c2d_2008, ehrenfreund_laboratory_1999} We focus on segregation here. Understanding the conditions under which H$_2$O:CO$_2$ ice mantles segregate is therefore important for interpreting the partitioning of carbon and oxygen between mixed and pure ice reservoirs in protostellar envelopes and disks. Segregation can influence inferred CO$_2$ snowline locations and subsequent ice chemistry, including excited-state oxygen (O$^{1}$D) reactions in cold regions where radical mobility is limited~\citep{bergner_oxygen_2019, brann_methyl_2025}. Laboratory constraints are increasingly important as JWST observations begin to resolve the abundance, distribution, and substructure of $^{12}$CO$_2$ and $^{13}$CO$_2$ ice along lines of sight in protostellar envelopes \citep{brunken_jwst_2024, brunken_jwst_2025}. Additionally, both CO$_2$ isotopologues have also been detected in the Class II disk HH 48 NE, where the ice composition appears not to be directly inherited from the protostellar stage \citep{sturmJWSTInventoryProtoplanetary2023, bergnerJWSTIceBand2024}.

Previous laboratory studies established the presence of ice segregation under astrophysically plausible conditions and provide some initial quantitative constraints \citep{sandford_physical_1990, ehrenfreund_laboratory_1999, hodyss_carbon_2008, oberg_quantification_2009}. However, these studies focused on binary CO$_2$:H$_2$O systems and have primarily characterized segregation through comparisons before and after annealing or over limited time intervals. In astrophysical environments, ice mantles are not binary mixtures of CO$_2$ and H$_2$O, but instead contain substantial fractions of other volatile species \citep{boogert_observations_2015}. CO, in particular, is abundant in interstellar ices and can co-deposit with CO$_2$ under cold cloud conditions. Thus, CO can change the ice structure which may impact diffusion pathways and CO$_2$ segregation behavior  \citep{pontoppidan_c2d_2008, collings_laboratory_2004}.

In this work, we investigate CO$_2$ segregation from H$_2$O under cryogenic, low-pressure conditions relevant to interstellar environments. We quantify the dependence of segregation behavior on the CO$_2$:H$_2$O mixing ratio, and examine how the presence of CO impacts both the rate at which CO$_2$ segregates and the amount of segregation. In Section \ref{sec:methods} we describe the experimental chamber and ice column density calculations. In Section~\ref{sec:Results}, we present results for CO$_2$:H$_2$O ices, including the impact of CO and temperature on CO$_2$ segregation. In Section \ref{sec:Discussion} we compare to previous CO$_2$:H$_2$O experiments, discuss the segregation mechanism as well as the astrophysical implications of these results, and their relevance for interpreting infrared observations of interstellar ices. 

\section{Experimental Methods} \label{sec:methods}
All experiments were conducted in the ultra-high vacuum SPACE KITTEN chamber (Surface Processing Apparatus for Chemical Experimentation-Kinetics of Ice Transformation in Thermal ENvironments) that was previously discussed in detail \citep{simon_entrapment_2019, simon_entrapment_2023}. The chamber has a base pressure of 10$^{-10}$ Torr and in the center of the chamber is a Caesium Iodide (CsI) substrate that is cooled down to 15 K by a closed-cycle Advanced Research Systems (ARS) Helium cryostat and temperature regulated with a Lakeshore Model 335 controller. 

Gases are dosed onto the substrate through a precision leak valve connected to a gas line with a base pressure of $10^{-5}$ Torr. The following gases are used in this study: $^{13}$CO (Millipore Sigma, 99.9 atom \%$^{13}$C), CO$_2$ (Millipore Sigma, 99.9 atom \%$^{12}$C), and deionized H$_2$O. \textcolor{black}{For each mixture the gas was individually introduced into the gas line and collected in flasks with predetermined volumes. We pumped out the gas line for one hour between gases prior to mixing and depositing on the sample substrate.} We pre-mixed the two components (CO$_2$, and H$_2$O) or three components ($^{13}$CO, CO$_2$, and H$_2$O) for twenty minutes in the gasline prior to dosing to create a mixed ice at 15 K. The ices are monitored in real time with a Bruker Vertex 70 Fourier transform infrared spectrometer (FTIR) in transmission mode with a liquid N$_2$ cooled mercury cadmium telluride (MCT) detector. A Pfieffer QMG 220 M2 quadrupole mass spectrometer (QMS) senses background gas composition in the chamber.

\begin{deluxetable}{lcc}
\tabletypesize{\scriptsize}
\tablecaption{IR Peak Locations and Band Strengths}
\label{tab:band_strengths}
\tablehead{
\colhead{Species} & \colhead{Line Center} & \colhead{Band Strength} \\
 & \colhead{(cm$^{-1}$)} & \colhead{(cm molecule$^{-1}$)}
}
\startdata
$^{13}$CO & 2100 & $1.33\times10^{-17}$ \\
CO$_2$    & 2340 & $1.10\times10^{-16}$ \\
H$_2$O    & 3330 & $2.20\times10^{-16}$  \\
\enddata
\tablecomments{Line centers are from Experiment \#5 and band strengths are from \citet{bouilloud_bibliographic_2015}.}
\end{deluxetable}

All IR spectra were analyzed using single or multi-Gaussian fits following the subtraction of a local linear baseline. Each infrared spectra is an average of 128 scans taken using 1 cm$^{-1}$ resolution with a clean CsI for the background reference spectra at the experimental temperature. Molecule column densities $N_i$ are calculated from 

\begin{equation}
\label{eqn_ML}
    N_i = \frac{2.3}{A_i}\int Abs(\tilde{\nu})\,d\tilde{\nu}
\end{equation}

where $\int Abs(\tilde{\nu}) d\tilde{\nu}$ is the integrated IR absorbance band and $A_i$ is the band strength. We convert column densities to the number of monolayers (ML) using the relation that 1 ML is 1 $\times$ 10$^{15}$ molecules cm\textcolor{black}{$^{-2}$} \citep{callen_adsorption_1990}. Table \ref{tab:band_strengths} lists the band strengths for the species of interest. We calculate all column densities after deposition at 15 K, before annealing. 
\textcolor{black}{From these we calculate $x_{\rm CO_2}/x_{\rm H_2O} = N_{\rm CO_2}/N_{\rm H_2O}$, $x_{\rm CO}/x_{\rm H_2O} = N_{\rm CO}/N_{\rm H_2O}$, and $x_{\rm CO}/x_{\rm CO_2} = N_{\rm CO}/N_{\rm CO_2}$. Band strengths change upon mixing \citep{mateInfraredOpticalConstants2025}, so we scale each pure-ice band strength by $A'_{\rm mix}/A'_{\rm pure}$, using linear fits to the binary and ternary mixtures of \citet{mateInfraredOpticalConstants2025}. We assume $^{13}$CO changes by the same fraction as $^{12}$CO. The specific band strength for each experiment and additional details about this calculation is listed in Appendix \ref{appendix:band_strengths}. These ratios carry a $\sim$7\% uncertainty \citep{mateInfraredOpticalConstants2025}. The correction lowers the binary CO$_2$:H$_2$O ratio by up to 18\%, with the largest effect in the most CO$_2$-rich ices. In the ternary ices it changes CO$_2$:H$_2$O by less than 5\% and lowers CO:H$_2$O and CO:CO$_2$ by up to 10\%. We take the gas-phase CO$_2$:H$_2$O ratio during each dose from the QMS as the ratio of the baseline-subtracted m/z 44 and m/z 18 ion currents integrated over the dose, and scaled by $\sqrt{m_{\rm H_2O}/m_{\rm CO_2}}$ to convert partial pressure to flux. The IR and QMS CO$_2$:H$_2$O ratios agree to $\sim$4\% rms.}

Table \ref{tab:exp_summary} lists all the experiments.  After dosing, IR spectra were collected every 90 seconds while the sample was annealed at 5 K/min to the target experimental temperature (60–72 K), and then held at that temperature for 110 minutes. \textcolor{black}{We use \ch{^{13}CO} instead of \ch{^{12}CO} because \ch{^{12}CO} is degenerate at $m/z$ = 28 with both background \ch{N2} and the \ch{CO+} cracking fragment of \ch{CO2}; monitoring \ch{^{13}CO} at $m/z$ = 29 therefore allows us to track CO in the ice independently of \ch{CO2} by QMS during the warm-up and throughout the experiment. Although the two isotopologues differ slightly in sublimation temperature (0.1 K) and binding energy ($15 \pm 11$ K) \citep{smithIsotopeEffectSublimation2021}, these differences are negligible over our 60--72 K range, and we do not expect a measurable isotopic effect on CO diffusion in the matrix. Additionally, we conducted one experiment with \ch{^{13}CO2} and \ch{H2O} and observed no isotopic impact to segregation.}\footnote{All data products are available on Zenodo at \href{https://doi.org/10.5281/zenodo.21249286}{https://doi.org/10.5281/zenodo.21249286} }

\begin{deluxetable}{l c c c c c c c} 
\tabletypesize{\scriptsize}
\label{tab:exp_summary}
\tablewidth{0pt} 
\tablecaption{Experiment Summary}
   \tablehead{
\colhead{Experiment} &
\colhead{Temperature} &
\colhead{Composition} &
\colhead{Ratio} &
\colhead{Thickness} &
\colhead{$y_0$} &
\colhead{$k$} &
\colhead{SS CO$_2$ Seg} \\
\colhead{} &
\colhead{(K)} &
\colhead{} &
\colhead{} &
\colhead{(ML)$^{1}$} &
\colhead{($\%$)} &
\colhead{(min$^{-1}$)} &
\colhead{($\%$)$^{2}$}
}
\startdata
1  & 70 & CO$_2$ & 100 & 36$\pm$9 &&&  \\ % 0903 2 (1), Fig 1
\hline
2  & 70 & CO$_2$:H$_2$O & 16:100 & 250$\pm$40 & 4 & 1.2 & 1.3 \\ % 1201 2 (2), Fig 3
% 3  & 70 & CO$_2$:H$_2$O & 27:100 & 38$\pm$6 & 23 & 8.6 & 18 \\ % 0812 (3), Fig 3
% 4  & 70 & CO$_2$:H$_2$O & 39:100 & 120$\pm$18 & 4 & 16 & 25 \\ % 0908 (4), Fig 3,5a
% 5  & 70 & CO$_2$:H$_2$O & 46:100 & 110$\pm$16 & 6 & 0.0 & 31 \\ % 0825 (5), Fig 1-3
\textcolor{black}{3}  & \textcolor{black}{70} & \textcolor{black}{CO$_2$:H$_2$O} & \textcolor{black}{24:100} & \textcolor{black}{97$\pm$16}  & \textcolor{black}{4.9} & \textcolor{black}{0.10} & \textcolor{black}{7.4} \\ % 08182026_2
\textcolor{black}{4}  & \textcolor{black}{70} & \textcolor{black}{CO$_2$:H$_2$O} & \textcolor{black}{30:100} & \textcolor{black}{109$\pm$17} & \textcolor{black}{5.3} & \textcolor{black}{0.08} & \textcolor{black}{8.5} \\ % 08292026_2
\textcolor{black}{5}  & \textcolor{black}{70} & \textcolor{black}{CO$_2$:H$_2$O} & \textcolor{black}{34:100} & \textcolor{black}{110$\pm$17} & \textcolor{black}{3.7} & \textcolor{black}{0.10} & \textcolor{black}{11} \\ % 8292026
\textcolor{black}{6$^\dagger$}  & \textcolor{black}{70} & \textcolor{black}{CO$_2$:H$_2$O} & \textcolor{black}{38:100} & \textcolor{black}{118$\pm$18} & \textcolor{black}{3.8} & \textcolor{black}{0.06} & \textcolor{black}{11}  \\ % 09092026_2
\textcolor{black}{7$^\dagger$}  & \textcolor{black}{70} & \textcolor{black}{CO$_2$:H$_2$O} & \textcolor{black}{39:100} & \textcolor{black}{140$\pm$20} & \textcolor{black}{4.0} & \textcolor{black}{0.06} & \textcolor{black}{9.9} \\ % 09162026_2
\textcolor{black}{8$^\dagger$}  & \textcolor{black}{70} & \textcolor{black}{CO$_2$:H$_2$O} & \textcolor{black}{40:100} & \textcolor{black}{131$\pm$20} & \textcolor{black}{4.0} & \textcolor{black}{0.07} & \textcolor{black}{13}  \\ % 9162026
\textcolor{black}{9}  & \textcolor{black}{70} & \textcolor{black}{CO$_2$:H$_2$O} & \textcolor{black}{52:100} & \textcolor{black}{95$\pm$14}  & \textcolor{black}{7.9} & \textcolor{black}{0.05} & \textcolor{black}{22}  \\ % 8182026
\textcolor{black}{10$^3$} & \textcolor{black}{70} & \textcolor{black}{$^{13}$CO$_2$:H$_2$O} & \textcolor{black}{50:100} & \textcolor{black}{116$\pm$17} & \textcolor{black}{6.7} & \textcolor{black}{0.08} & \textcolor{black}{18} \\ % 9242026
\hline
\textcolor{black}{11}  & 70 & $^{13}$CO:CO$_2$:H$_2$O & \textcolor{black}{21:16:100} & 290$\pm$44 & 2 & 0.93 & 3.3 \\ % 0302, Fig 4,5b
\textcolor{black}{12$^*$} & 70 & $^{13}$CO:CO$_2$:H$_2$O & \textcolor{black}{22:17:100} & 310$\pm$45 & 3 & 1.3 & 3.4 \\ % 0227 2, Fig 4
\textcolor{black}{13$^*$} & 70 & $^{13}$CO:CO$_2$:H$_2$O & \textcolor{black}{22:17:100} & 300$\pm$44 & 3 & 2.0 & 5.1 \\ % 0227, Fig 4
\textcolor{black}{14} & 70 & $^{13}$CO:CO$_2$:H$_2$O & \textcolor{black}{15:17:100} & 270$\pm$43 & 0 & 1.4 & 0.1 \\ % 0219 2, Fig 4
\textcolor{black}{15} & 70 & $^{13}$CO:CO$_2$:H$_2$O & 15:18:100 & 280$\pm$43 & 3 & 0.26 & 1.9 \\ % 0219, Fig 4
\textcolor{black}{16$^*$} & 70 & $^{13}$CO:CO$_2$:H$_2$O & \textcolor{black}{23:18:100} & 310$\pm$45 & 3 & 1.3 & 5.0 \\ % 0302 2, Fig 4
\textcolor{black}{17} & 70 & $^{13}$CO:CO$_2$:H$_2$O & \textcolor{black}{35:18:100} & 310$\pm$43 & 5 & 2.2 & 8.4 \\ % 1201 (12), Fig 5b
\textcolor{black}{18$^*$} & 70 & $^{13}$CO:CO$_2$:H$_2$O & \textcolor{black}{23:19:100} & 310$\pm$45 & 3 & 1.3 & 6.4 \\ % 0226, Fig 4,5b
\textcolor{black}{19$^*$} & 70 & $^{13}$CO:CO$_2$:H$_2$O & \textcolor{black}{26:19:100} & 310$\pm$45 & 4 & 1.0 & 6.2 \\ % 0303, Fig 4
\textcolor{black}{20} & 70 & $^{13}$CO:CO$_2$:H$_2$O & \textcolor{black}{4:19:100} & 270$\pm$44 & 2 & 1.3 & 4.0 \\ % 0929 (9), Fig 5b
\textcolor{black}{21} & 70 & $^{13}$CO:CO$_2$:H$_2$O & \textcolor{black}{11:20:100} & 260$\pm$41 & 4 & 1.4 & 5.4 \\ % 1014 (10), Fig 5b
\textcolor{black}{22$^*$} & 70 & $^{13}$CO:CO$_2$:H$_2$O & \textcolor{black}{24:20:100} & 310$\pm$44 & 2 & 1.9 & 7.2 \\ % 0225 2, Fig 4,5b
\textcolor{black}{23} & 70 & $^{13}$CO:CO$_2$:H$_2$O & \textcolor{black}{19:21:100} & 260$\pm$39 & 4 & 1.2 & 8.8 \\ % 0220, Fig 4
\textcolor{black}{24} & 70 & $^{13}$CO:CO$_2$:H$_2$O & \textcolor{black}{27:22:100} & 280$\pm$39 & 3 & 2.3 & 10 \\ % 0225, Fig 4
% \textcolor{black}{25} & 70 & $^{13}$CO:CO$_2$:H$_2$O & 38:41:100 & 140$\pm$18 & 5 & 19 & 34 \\ % 0903 (7), Fig 5a
% \textcolor{black}{26} & 70 & $^{13}$CO:CO$_2$:H$_2$O & 39:42:100 & 140$\pm$19 & 4 & 22 & 35 \\ % 0915 (6), Fig 5a
% \textcolor{black}{27} & 70 & $^{13}$CO:CO$_2$:H$_2$O & 200:50:100 & 240$\pm$31 & 4 & 18 & 31 \\ % 0905 (8), Fig 5a
\hline
\textcolor{black}{25} & 60 & $^{13}$CO:CO$_2$:H$_2$O & \textcolor{black}{28:25:100} & 320$\pm$44 & 1 & 2.7 & 1.1\\ %% 0410
\textcolor{black}{26} & 62.5 & $^{13}$CO:CO$_2$:H$_2$O & \textcolor{black}{28:25:100} & 310$\pm$43 & 2 & 0.11 & 2.2\\ %% 0410_2
\textcolor{black}{27} & 63.5 & $^{13}$CO:CO$_2$:H$_2$O & \textcolor{black}{27:24:100} & 310$\pm$42 & 1 & 1.0 & 3.6 \\ %% 0423
\textcolor{black}{28} & 65 & $^{13}$CO:CO$_2$:H$_2$O & \textcolor{black}{27:22:100} & 310$\pm$44 & 0 & 1.4 & 9.4 \\ %% 0409
\textcolor{black}{29} & \textcolor{black}{65} & \textcolor{black}{$^{13}$CO:CO$_2$:H$_2$O} & \textcolor{black}{29:26:100} & \textcolor{black}{280$\pm$40} & \textcolor{black}{1.7} & \textcolor{black}{0.04} & \textcolor{black}{9.3} \\ % 8312026
\textcolor{black}{30} & 68 & $^{13}$CO:CO$_2$:H$_2$O & \textcolor{black}{27:23:100} & 280$\pm$39 & 2 & 0.61 & 8.4 \\ % 0304, Fig 4
\textcolor{black}{31} & 68 & $^{13}$CO:CO$_2$:H$_2$O & \textcolor{black}{26:22:100} & 280$\pm$40 & 2 & 2.3 & 10 \\ % 0304 2, Fig 4
\textcolor{black}{32} & 72 & $^{13}$CO:CO$_2$:H$_2$O & \textcolor{black}{27:20:100} & 310$\pm$43 & 8 & 1.8 & 7.9 \\ % 0303 2, Fig 4
\enddata
\tablenotetext{1}{The total thickness includes error from the Gaussian fitting as well as 20\% on all band strengths.}
\vspace*{-.7\baselineskip}
% \tablenotetext{2}{We adopt an 11.9\% uncertainty on the segregation fraction for CO$_2$:H$_2$O ices, derived from the fiducial experiments (See Appendix~\ref{appendix:fid_co2_h2o}). Fiducial experiments (6, 7, and 8) are marked with $^\dagger$.}
% \vspace*{-.7\baselineskip}
% \tablenotetext{3}{There is a \textcolor{black}{14.8}\% error on the segregation for  ices (See Appendix \ref{appendix:fid}). The fiducial $^{13}$CO:CO$_2$:H$_2$O are experiments 12,13,16 \& 18,19,22 and are denoted with a $^* $.} 
% \vspace*{-.7\baselineskip}
\tablenotetext{2}{\textcolor{black}{The segregation fraction is calculated from the segregated and mixed $\nu_1+\nu_3$ components.  The total uncertainty is 14\% for binary CO$_2$:H$_2$O experiments and 17\% for ternary $^{13}$CO:CO$_2$:H$_2$O experiments. The fiducial CO$_2$:H$_2$O experiments (6, 7, and 8) are marked with $^\dagger$. The fiducial $^{13}$CO:CO$_2$:H$_2$O experiments (12,13,16 \& 18,19,22) are denoted with a $^* $. (see Appendix \ref{appendix:band_strengths}, \ref{appendix:fid_co2_h2o}, \ref{appendix:fid}})}
\vspace*{-.7\baselineskip}
\tablenotetext{3}{\textcolor{black}{Conducted in SPACE CAT Apparatus \citep{brann_methyl_2025}}}
% \vspace*{-.7\baselineskip}
\end{deluxetable}

\section{Results} \label{sec:Results}
\begin{figure*} [!htb]
\plotone{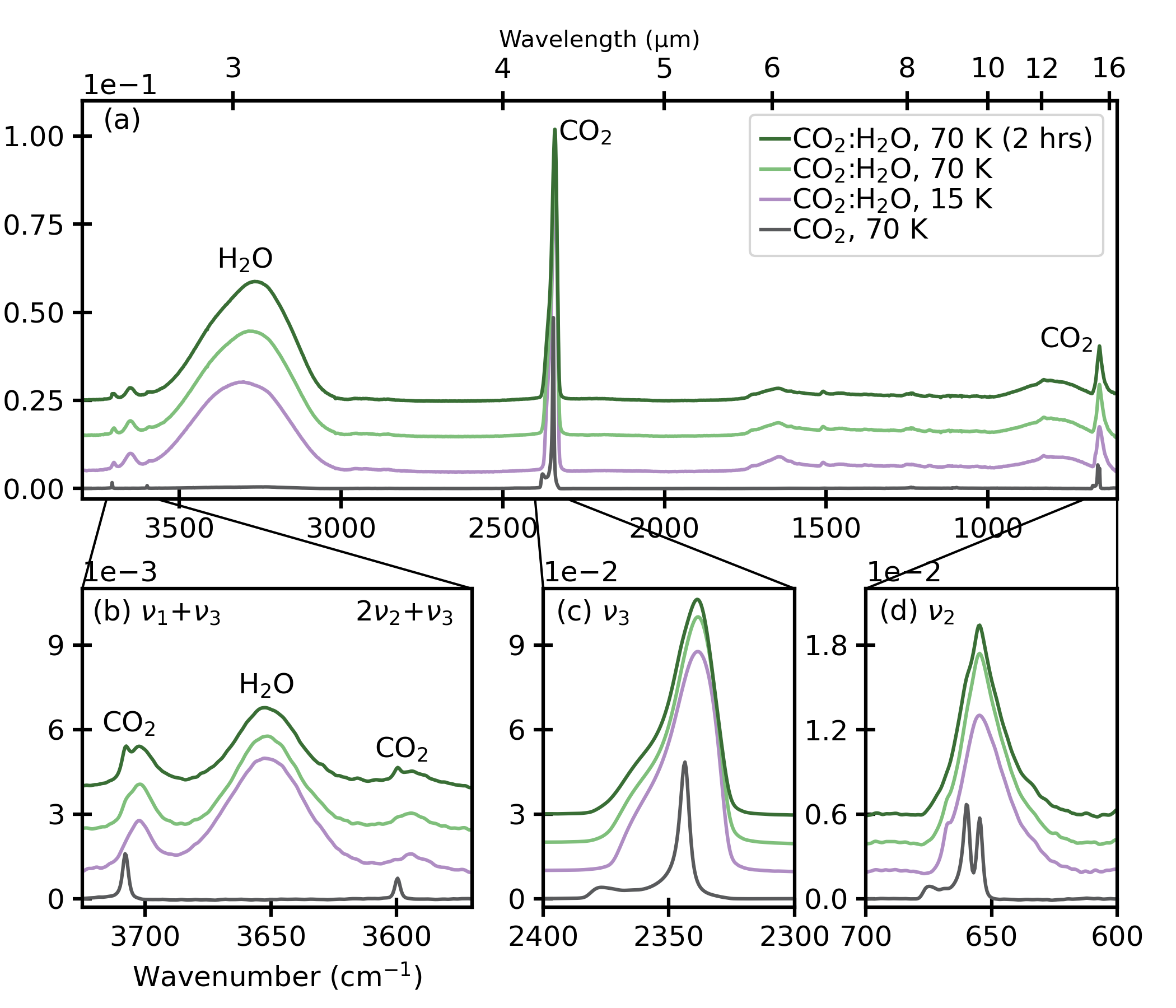}
% \plotone{before_after_v2.png}
% \includegraphics[]{before_afer_v2.png}
\caption{(a) IR spectra of a \textcolor{black}{130}-\textcolor{black}{mono}layer carbon dioxide and water (CO$_2$:H$_2$O, \textcolor{black}{40:100}, Experiment \textcolor{black}{$\#8$)} ice as deposited at 15 K (purple) and after annealing to 70 K, and after waiting at 70 K for \textcolor{black}{110 min}. A pure CO$_2$ spectrum (grey) is shown for reference. As a result of the thermal anneal and as a marker of CO$_2$ segregation, CO$_2$ IR spectral features sharpen at 3707 cm$^{-1}$, 3600 cm$^{-1}$ (b), 2343 cm$^{-1}$ (c), and 660 cm$^{-1}$ (d). All CO$_2$:H$_2$O spectra are offset for clarity. 
\label{fig:before_after}}
\end{figure*}

\subsection{CO$_2$:H$_2$O Spectra and Segregation Quantification}

\begin{deluxetable}{l c c} [h]
\tabletypesize{\scriptsize}
\tablewidth{0pt}
\tablecaption{Infrared Spectral Assignments\label{tab:ir_assignments}}
\tablehead{
\colhead{Species} &
\colhead{Mode} &
\colhead{Position} \\
\colhead{} &
\colhead{} &
\colhead{(cm$^{-1}$)}
}
\startdata
H$_2$O & O--H stretch & 3600--3000 \\
H$_2$O & Dangling O--H & 3650 \\
H$_2$O & Bend & 1657 \\
H$_2$O & Libration & 760 \\
\hline
CO$_2$ & $\nu_1+\nu_3$ & 3708 \\
CO$_2$ & $2\nu_2+\nu_3$ & 3600 \\
CO$_2$ & $\nu_3$ asymmetric stretch & 2343 \\
CO$_2$ & $\nu_2$ bend & 660 \\
\enddata
\tablecomments{Assignments are taken from \citet{gerakines_infrared_1995, hodyss_carbon_2008, bouilloud_bibliographic_2015}. The H$_2$O peak positions are taken from the CO$_2$:H$_2$O ice deposited at 15 K, whereas the CO$_2$ peak positions correspond to the pure segregated component observed at 70 K.}
\end{deluxetable}

We identify CO$_2$ segregation through IR analysis of the ices. Figure~\ref{fig:before_after} shows IR spectra of a mixed \textcolor{black}{130}-\textcolor{black}{mono}layer CO$_2$:H$_2$O ice (Experiment \#\textcolor{black}{8} in Table \ref{tab:exp_summary}, \textcolor{black}{40:100}) deposited at 15 K (purple), after annealing to 70 K (light green), and after waiting at 70 K for \textcolor{black}{110 min} (dark green). \textcolor{black}{We chose 70~K as our fiducial temperature because it produced rapid segregation across a range of ice compositions while keeping the ice approximately compositionally stable over the two-hour hold. Tracking the \ch{CO2} band area during the isothermal anneal, we measure $\sim$6\% \ch{CO2} loss at 70~K compared with $\sim$13\% at 72~K.} Regions containing prominent CO$_2$ features are highlighted.

The IR spectra allow for assignment of molecular vibrational modes within the mixed ice, with the band positions observed in the mixed ice summarized in Table~\ref{tab:ir_assignments}. The H$_2$O features include the broad O--H stretching band between 3600 and 3000 cm$^{-1}$, the bending mode near 1657 cm$^{-1}$, and the libration mode near 760 cm$^{-1}$ \citep{gerakines_infrared_1995, hodyss_carbon_2008, bouilloud_bibliographic_2015}. There is also a dangling O--H feature near 3650 cm$^{-1}$, arising from surface H$_2$O molecules that are not fully coordinated within the hydrogen-bonding network \citep{buch_spectra_1991, thompson_sticking_2019, brann_acetonewater_2022}. These undercoordinated H$_2$O sites are sensitive to interactions with CO$_2$ \citep{mate_spectral_2021, bernstein_near-infrared_2005}. The CO$_2$ features are highlighted in Figure~\ref{fig:before_after}b--d. A reference spectrum of pure CO$_2$ (gray) deposited at 15 K and annealed to 70 K is also shown. 

Thermal annealing to 70 K significantly alters the CO$_2$ spectral features in the mixed ice. Consistent with previous studies \citep{hodyss_carbon_2008, oberg_quantification_2009, ehrenfreund_laboratory_1999, isokoski_porosity_2014}, the CO$_2$ IR modes become narrower and sharper. Additionally, we observe the onset of these CO$_2$ spectral changes during the anneal to 70 K. In the combination-band region, pure CO$_2$ features emerge at 3708 and 3600 cm$^{-1}$ (Figure~\ref{fig:before_after}b). The asymmetric stretch $\nu_3$ near 2343 cm$^{-1}$ grows and sharpens, consistent with the formation of CO$_2$-rich domains (Figure~\ref{fig:before_after}c). Lastly, the bending mode $\nu_2$ near 660 cm$^{-1}$ splits into a doublet (Figure~\ref{fig:before_after}d). Together, these spectral changes indicate segregation of CO$_2$ from the H$_2$O matrix into pure CO$_2$ domains during thermal annealing.

\begin{figure*} [!htb]
\plotone{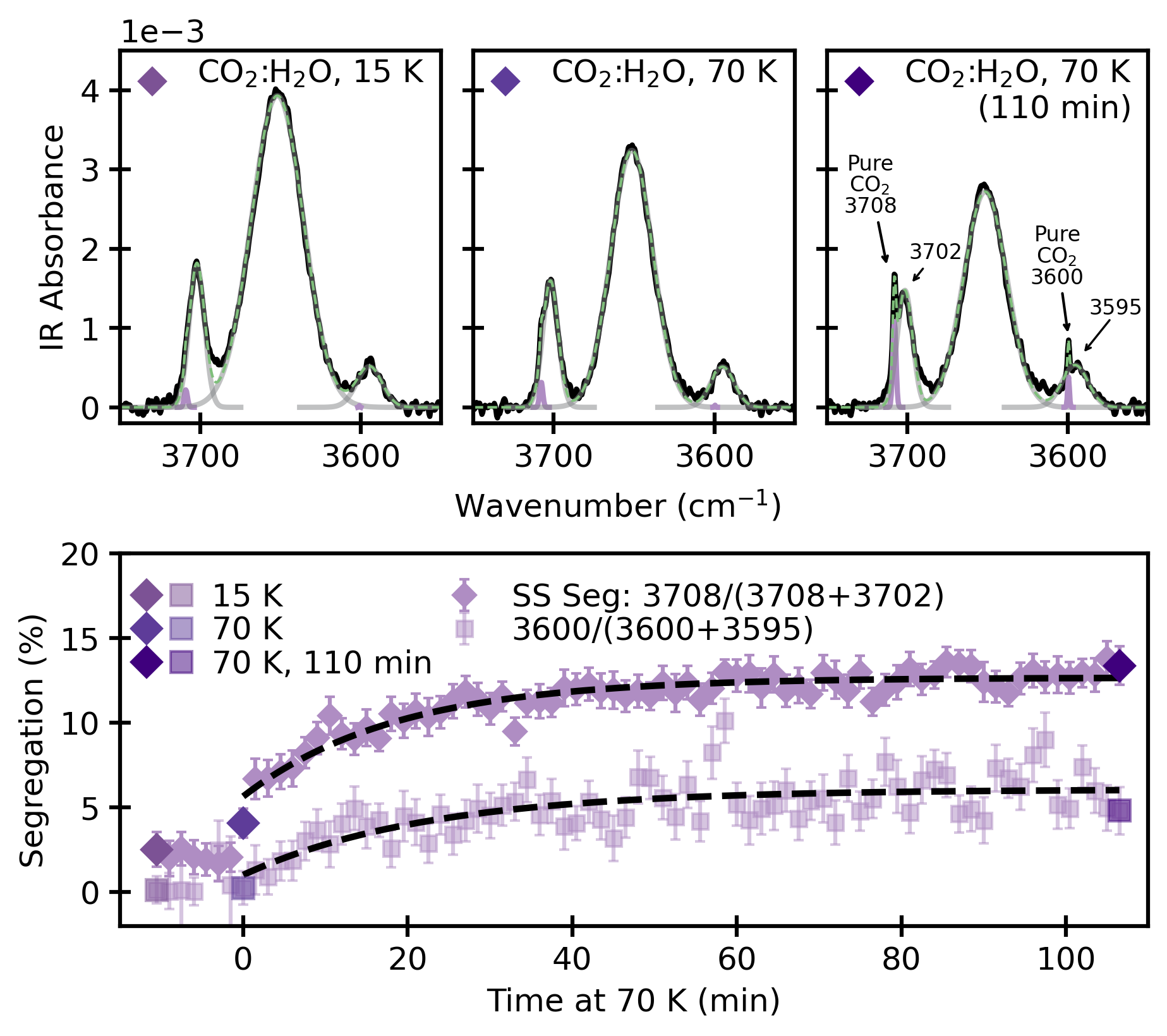}
% \plotone{before_after_v2.png}
% \includegraphics[]{before_afer_v2.png}
\caption{Example multi-Gaussian fits to selected IR features of a \textcolor{black}{130}-\textcolor{black}{mono}layer carbon dioxide and water (CO$_2$:H$_2$O, \textcolor{black}{40:100}, Experiment \textcolor{black}{$\#8$}). Spectra are shown as deposited at 15 K (top left), after annealing to 70 K (top center), and after holding at 70 K for \textcolor{black}{110 min} (top right). Measured IR spectra are shown in black, with the total fit shown in green. Five Gaussian components centered at 3708, 3702, 3652, 3600, and 3595 cm$^{-1}$ reproduce the CO$_2$ combination bands and H$_2$O dangling-bond features, with the segregated CO$_2$ components highlighted in purple. The degree of segregation (bottom) is quantified as the area ratio 3708 cm$^{-1}$\,/\,(3708 cm$^{-1}$ + 3702~cm$^{-1}$), but the ratio of 3600 cm$^{-1}$\,/\,(3600 cm$^{-1}$ + 3595~cm$^{-1}$) is given as reference.
\label{fig:CO2_curve_fit}}
\end{figure*}

To quantify the extent and timescale of this segregation, we track the evolution of the $\nu_1+\nu_3$ and the $2\nu_2+\nu_3$ CO$_2$ spectral features as a function of time at 70 K, as shown in Figure~\ref{fig:CO2_curve_fit}. In agreement with \citet{he_characterization_2018}, we propose using the $\nu_1+\nu_3$ combination mode as a diagnostic of pure crystalline CO$_2$ and CO$_2$ segregation. Additionally, the segregated component is more clearly resolved in this band than in the other CO$_2$ bands. 

To isolate the segregated and mixed CO$_2$ environments, we decompose each spectrum between 3750 and 3550 cm$^{-1}$ into five Gaussian components centered at 3708, 3702, 3652, 3600, and 3595 cm$^{-1}$ on top of a linear baseline. Two components are assigned to each CO$_2$ combination band, corresponding to segregated (purple) and mixed environments, while the fifth component accounts for the H$_2$O dangling bond interacting with CO$_2$ \citep{bernstein_near-infrared_2005}. Three representative spectral fits are shown for the ice as deposited at 15 K (top left), after annealing to 70 K (top center), and after holding at 70 K for \textcolor{black}{110 min} (top right). The degree of segregation is therefore quantified as the area ratio of the segregated CO$_2$ component at 3708 cm$^{-1}$ to the total CO$_2$ contribution at 3708 and 3702 cm$^{-1}$. \textcolor{black}{We note that this approach assumes comparable band strengths for pure and mixed CO$_2$ in the $\nu_1+\nu_3$ band; the associated uncertainty is described in Appendix \ref{appendix:band_strengths} and Table 2, Note 2.} As annealing proceeds, the relative area of the segregated CO$_2$ component increases, indicating CO$_2$ segregation from the H$_2$O matrix, and approaches a steady-state value after approximately one hour at 70 K. CO$_2$ segregation is quantified using the first-order growth model in Equation~\ref{eqn_growth}.

\begin{equation}
\label{eqn_growth}
y(t) = SS - \left(SS - y_0\right)e^{-kt}
\end{equation}

In Equation \ref{eqn_growth}, $y(t)$ quantifies the CO$_2$ segregation at an isothermal temperature as a function of time $t$, $y_0$ is its initial value at $t = 0$ at the segregation temperature (70 K) accounting for segregation during annealing, $SS$ is the steady-state percentage of CO$_2$ segregation, and $k$ is the pseudo--first-order rate constant. We find that the evolution of CO$_2$ segregation at 70 K is well described by this growth equation, with the fit yielding a steady-state CO$_2$ segregation of \textcolor{black}{13}\% for the 3708 cm$^{-1}$ peak. 

We initially investigate how CO$_2$ segregation depends on the initial ice composition. For each CO$_2$:H$_2$O experiment ($\#2$--\textcolor{black}{10}), we apply the Gaussian curve-fitting analysis to determine the steady state segregation after 2 hours at 70 K. \textcolor{black}{A 14\% uncertainty is applied to each steady state segregation value, combining the scatter measured in the three \textcolor{black}{CO$_2$:H$_2$O} fiducial experiments (Appendix~\ref{appendix:fid_co2_h2o}) with the uncertainty from assuming equal $\nu_1+\nu_3$ band strengths for segregated and mixed CO$_2$ (Appendix~\ref{appendix:band_strengths}).}

\begin{figure}
\plotone{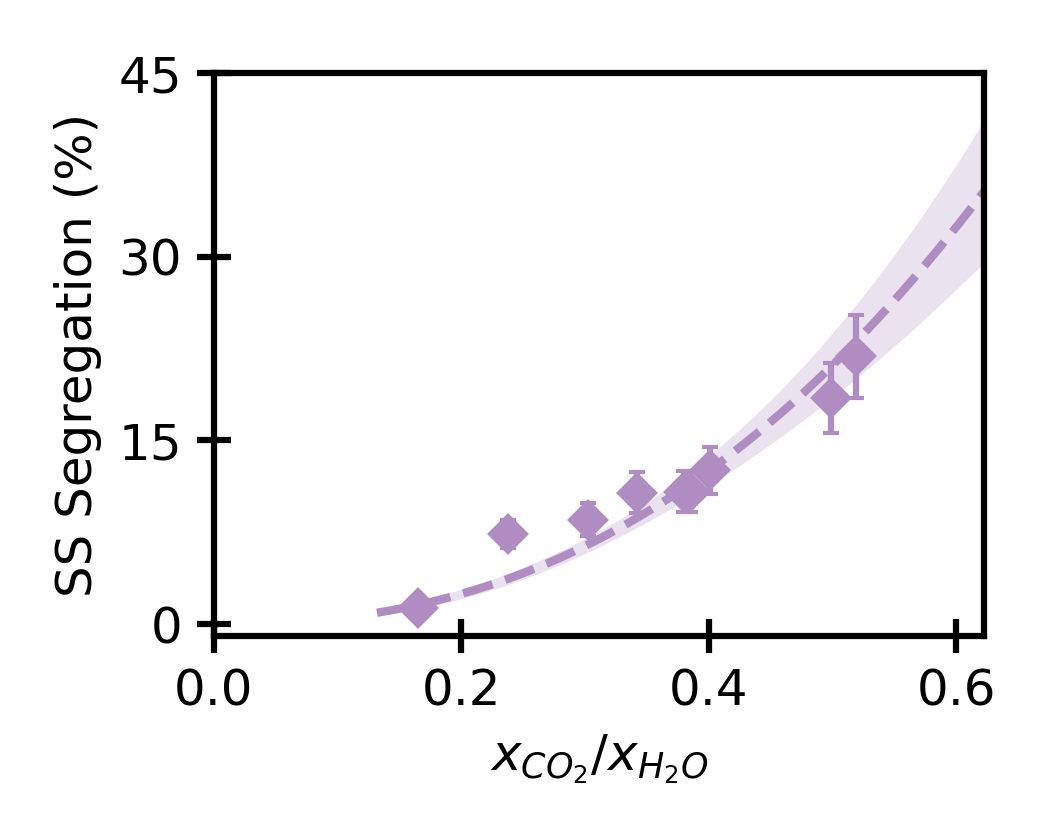}
\caption{Steady state (SS) segregation of CO$_2$ in CO$_2$:H$_2$O ices as a function of CO$_2$/H$_2$O ratio at 70 K, whereby segregation increases as the amount of CO$_2$ increases. The dashed curve shows the power law fit, and the shaded region indicates the 1$\sigma$ confidence band.}
\label{fig:co2_segregation}
\end{figure}

Figure~\ref{fig:co2_segregation} shows the steady-state CO$_2$ segregation as a function of the initial CO$_2$/H$_2$O ratio in the ice. CO$_2$ segregation increases with increasing CO$_2$ fraction. We describe the composition dependence using a power law (Equation~\ref{eqn_power_law}), with the shaded region in Figure~\ref{fig:co2_segregation} indicating the associated $1\sigma$ confidence interval. The power-law form is motivated by the increase in CO$_2$--CO$_2$ association and CO$_2$-rich domain formation as the CO$_2$/H$_2$O ratio increases.

\begin{equation}
SS_{\mathrm{seg}}
=
B (r_{\mathrm{CO_2}})^{\beta},
\qquad
r_{\mathrm{CO_2}} = \frac{x_{\mathrm{CO_2}}}{x_{\mathrm{H_2O}}}
\label{eqn_power_law}
\end{equation}

$SS_{\mathrm{seg}}$ is the \% of CO$_2$ segregation and $r_{\mathrm{CO_2}}=x_{\mathrm{CO_2}}/x_{\mathrm{H_2O}}$ is the initial CO$_2$ abundance relative to H$_2$O. The coefficient $B$ sets the overall segregation amplitude, while the exponent $\beta$ describes how sensitively the steady-state segregation responds to changes in the CO$_2$/H$_2$O ratio. From this analysis, we find \textcolor{black}{$B=1.05\pm0.27$} and \textcolor{black}{$\beta=2.3\pm0.2$}. The steep dependence demonstrates that segregation is sensitive to the local CO$_2$ environment and not just the bulk CO$_2$ abundance. \textcolor{black}{The value of $\beta \approx 2.3$ is close to the $\beta = 2$ expected for a process whereby two CO$_2$ molecules encounter each other.} This dependence is astrophysically relevant because, in low-mass protostellar sources, CO$_2$ initially mixed with H$_2$O ranges from roughly 10--30\% in the H$_2$O-rich component \citep{pontoppidan_c2d_2008}.

\subsection{CO:CO$_2$:H$_2$O Ices}
\begin{figure}
\centering
\plotone{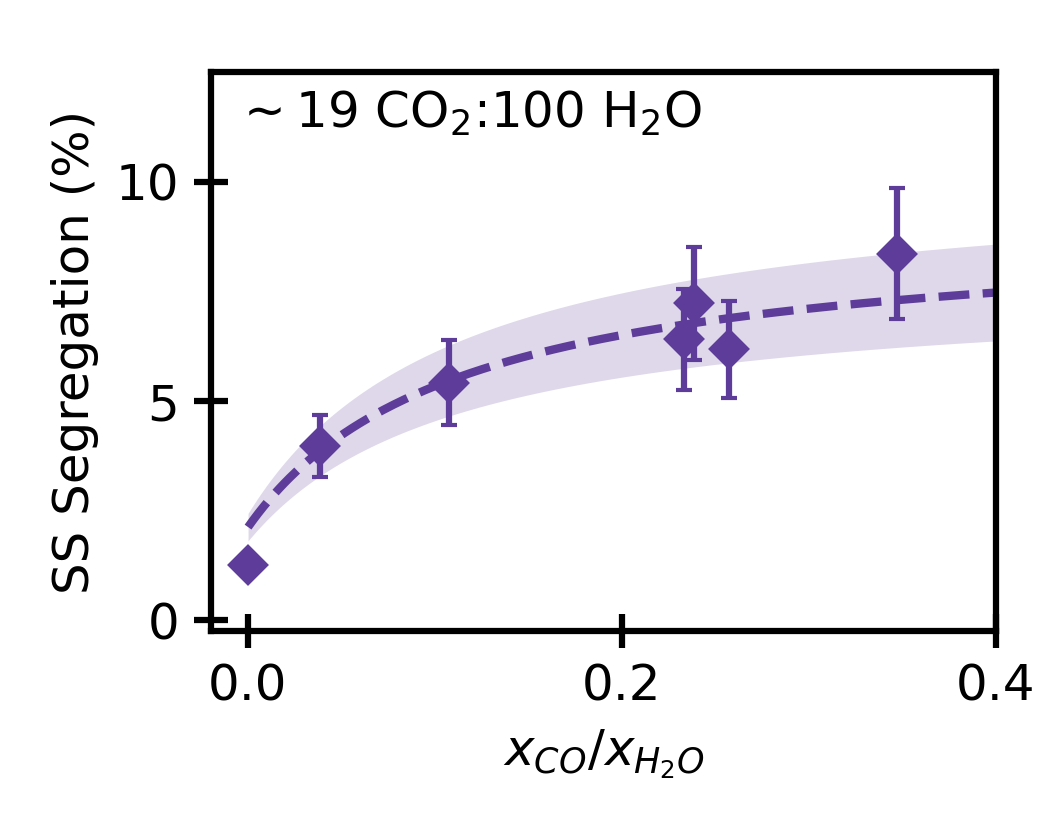}
\caption{Segregation of CO$_2$ in CO:CO$_2$:H$_2$O ices as a function of CO/H$_2$O ratio at 70 K. \textcolor{black}{For astrophysically relevant ($\sim$19 CO$_2$:100 H$_2$O) ices}, segregation increases modestly with CO. Dashed lines indicate fit to the data, and error bars are 1$\sigma$.}
\label{fig:co_co2_seg_high}
\end{figure}

\begin{figure} 
\begin{centering}
\plotone{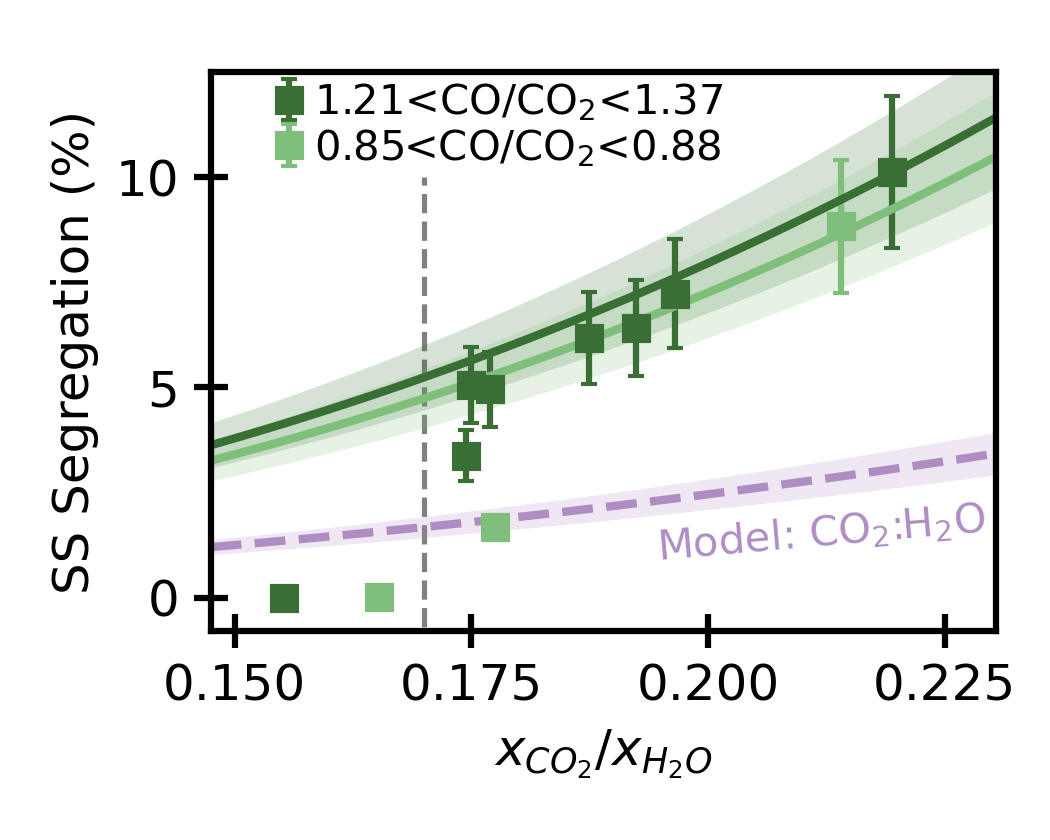}
\caption{Segregation of CO$_2$ in CO:CO$_2$:H$_2$O ices as a function of CO$_2$/H$_2$O ratio at 70 K. The ices are divided into two groups based on their CO/CO$_2$ ratios. The dashed purple curve shows the CO$_2$:H$_2$O power-law model, and the solid green curve shows the CO-enhanced model which multiplies the CO$_2$:H$_2$O baseline by the Langmuir-like CO-enhancement term. The CO-containing mixtures exhibit enhanced CO$_2$ segregation relative to the binary CO$_2$:H$_2$O baseline. Error bars are 1$\sigma$.}
\label{fig:3comp_constant_co}
\end{centering}
\end{figure}

CO is a major constituent of interstellar ice mantles \citep{boogert_observations_2015}. Because CO is more weakly bound than both CO$_2$ and H$_2$O, it becomes mobile at lower temperatures and can redistribute within the ice matrix during mild thermal processing \citep{al-halabi_adsorption_2004}. The presence of CO may therefore alter the local ice structure and the mobility of other species, potentially influencing CO$_2$ segregation. We propose that CO may enhance CO$_2$ mobility in two ways: by disrupting the local ice structure while present in the matrix, allowing CO$_2$ to diffuse more readily, and by creating diffusion channels as CO sublimates. To explore the impact of CO, we consider two water-dominated regimes: (1) experiments in which the CO$_2$:\ch{H2O} ratio is fixed while the CO/(CO:CO$_2$:\ch{H2O}) fraction varies (Figure~\ref{fig:co_co2_seg_high}), and (2) experiments in which the CO/CO$_2$ ratio is held constant while the CO$_2$:\ch{H2O} ratio varies (Figure~\ref{fig:3comp_constant_co}).

\begin{figure} [!htb]
\plotone{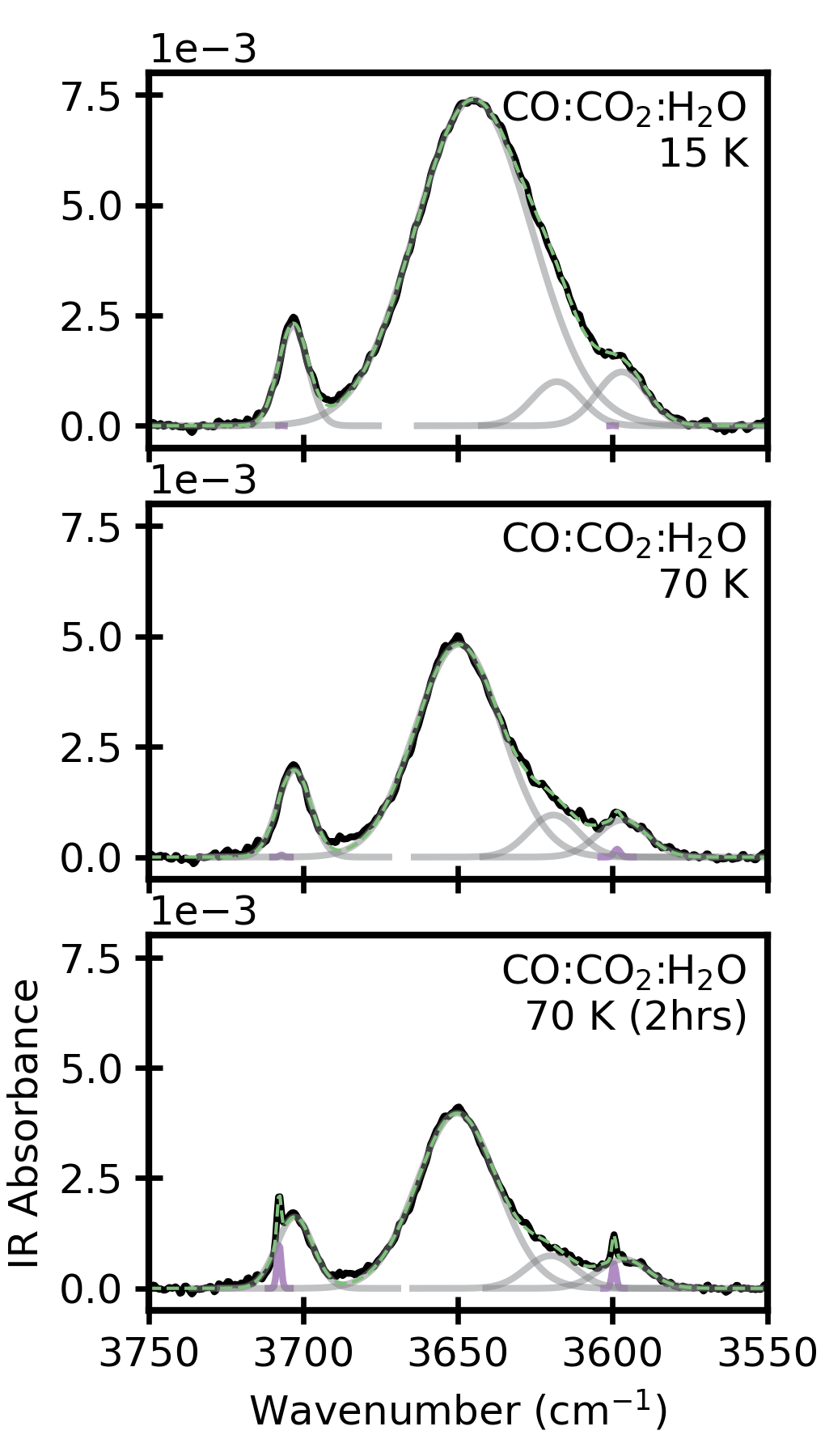}
% \plotone{before_after_v2.png}
% \includegraphics[]{before_afer_v2.png}
\caption{Example multi-Gaussian fits to selected IR features of a 310-\textcolor{black}{mono}layer CO:CO$_2$:H$_2$O ice (\textcolor{black}{23:19:100}, Experiment \#\textcolor{black}{18}). Spectra are shown as deposited at 15 K, after annealing to 70 K, and after holding at 70 K for two hours. Measured IR spectra are shown in black, with the total fit shown in green. Six Gaussian components centered at 3708, 3702, 3652, 3620, 3600, and 3595 cm$^{-1}$ reproduce the CO$_2$ combination bands and H$_2$O dangling-bond features, with the segregated CO$_2$ components highlighted in purple.
\label{fig:co_co2_h2o_spectra}}
\end{figure}

Figure~\ref{fig:co_co2_h2o_spectra} shows IR spectra from experiment \textcolor{black}{\#18} (310-\textcolor{black}{mono}layers, CO:\ch{CO2}:\ch{H2O}, \textcolor{black}{23:19:100}) at deposition (15 K), after annealing to 70 K, and after two hours at 70 K. We follow the same curve-fitting procedure with a linear baseline used for the \ch{CO2}:\ch{H2O} experiments, but include an additional Gaussian component for the \ch{H2O} dangling bond at 3620 cm$^{-1}$. Compared to the binary \ch{CO2}:\ch{H2O} experiment with a similar CO$_2$:\ch{H2O} ratio, the CO-containing ice exhibits greater steady state CO$_2$ segregation, increasing from 1.3\% in Experiment \#2 to 6.4\% in Experiment \#\textcolor{black}{18}. This experiment suggests that CO may enhance \ch{CO2} segregation, motivating us to examine a wider range of CO:\ch{CO2} and \ch{CO2}:\ch{H2O} ratios in ternary ices.

First, Figure~\ref{fig:co_co2_seg_high} shows the steady-state (SS) CO$_2$ segregation as a function of CO abundance for mixed CO:CO$_2$:H$_2$O ices  \textcolor{black}{corresponding to the astrophysically typical CO$_2$ abundance ($\sim$19:100) in interstellar ice mantles.  \textcolor{black}{A 17\% uncertainty is applied to each steady state segregation value, combining the scatter measured in the two groups of three CO:CO$_2$:H$_2$O fiducial experiments \textcolor{black}{(Appendix~\ref{appendix:fid}, Figures~\ref{fig:appendix_curve_fit} and \ref{fig:appendix_fid})} with the \textcolor{black}{7\%} uncertainty from assuming equal $\nu_1+\nu_3$ band strengths for segregated and mixed CO$_2$ \textcolor{black}{(Appendix~\ref{appendix:band_strengths})}.}
 We find that the steady-state CO$_2$ segregation increases with increasing CO content.}

To isolate the effect of CO, we fit the CO dependence with a Langmuir-like saturation function, \citep{langmuirADSORPTIONGASESPLANE1918}, Equation \ref{eqn_co_enhancement}. This form is motivated by the idea that CO modifies a finite population of H$_2$O-rich trapping environments, weakening H$_2$O–CO$_2$ interactions and allowing CO$_2$ molecules to more readily reorganize into CO$_2$-rich domains. The saturation behavior reflects the finite number of such trapping or interaction sites: once the CO abundance is sufficiently high relative to $K_{CO}$, additional CO produces little further increase in segregation.

\begin{equation}
\begin{aligned}
SS_{\mathrm{seg}}
&=
B
\left(
\frac{x_{\mathrm{CO_2}}}{x_{\mathrm{H_2O}}}
\right)^{\beta}
\left[
1+
\gamma
\frac{r_{\mathrm{CO}}}{K_{\mathrm{CO}}+r_{\mathrm{CO}}}
\right] \\
&=
S_0
\left[
1+
\gamma
\frac{r_{\mathrm{CO}}}{K_{\mathrm{CO}}+r_{\mathrm{CO}}}
\right]
\end{aligned}
\label{eqn_co_enhancement}
\end{equation}

$S_0$ is the baseline segregation without CO ($S_{\mathrm{seg}}$ in Equation~\ref{eqn_power_law}), and $r_{\mathrm{CO}} = x_{\mathrm{CO}}/x_{\mathrm{H_2O}}$ is the CO abundance relative to the H$_2$O matrix. The term $r_{\mathrm{CO}}/(K_{\mathrm{CO}}+r_{\mathrm{CO}})$ represents the fraction of CO-sensitive environments modified by CO, where $K_{\mathrm{CO}}$ is the half-saturation CO/H$_2$O ratio. The parameter $\gamma$ gives the maximum fractional enhancement in segregation. Using \textcolor{black}{$S_0 = 2.1\%$}, calculated from the CO$_2$:H$_2$O baseline relation at the representative low-CO$_2$ composition, the fit yields \textcolor{black}{$\gamma = 3.3 \pm 1.8$ and $K_{\mathrm{CO}} = 0.11 \pm 0.16$}. At high CO abundance, the enhancement factor approaches \textcolor{black}{$1+\gamma = 4.3$}, corresponding to a saturated segregation value of \textcolor{black}{$S_0(1+\gamma) \approx 9.0\%$}. These results indicate that \textcolor{black}{CO strongly enhances segregation relative to the binary baseline and that this enhancement levels off once CO becomes more abundant relative to H$_2$O.} The model fits the data remarkably well suggesting that the model derived on a subset of the experiments can be extrapolated to the full range of relevant ice compositions in the interstellar medium.

Second, we examine CO$_2$ segregation in mixed CO:CO$_2$:H$_2$O ices where the CO/CO$_2$ ratio is held approximately constant (Figure~\ref{fig:3comp_constant_co}) and the CO$_2$:H$_2$O ratio spans \textcolor{black}{16--22:100} to test CO$_2$ segregation in ternary ices with varying CO$_2$ content. In Figure \ref{fig:3comp_constant_co} the dashed purple curve shows the binary CO$_2$:H$_2$O power-law model from Equation~\ref{eqn_power_law}, evaluated over the CO$_2$:H$_2$O range of the three-component mixtures. The solid green curve shows the combined composition model from Equation~\ref{eqn_co_enhancement}, with the constants set by the fit to the data in Figure \ref{fig:co2_segregation} and \ref{fig:co_co2_seg_high} and using the average CO/CO$_2$ ratio of the corresponding ternary ices, \textcolor{black}{\(\mathrm{CO}/\mathrm{CO_2}=1.28\)}, dark green and \textcolor{black}{\(\mathrm{CO}/\mathrm{CO_2}=0.87\)}, light green. \textcolor{black}{The two groups straddle CO/CO$_2$ = 1, above which most CO$_2$ molecules are likely to have a CO neighbor (see Section~\ref{subsec:mechanism})}

Overall, there is strong agreement between the model and experiments with varying CO$_2$:H$_2$O concentrations. We find that CO appears to promote CO$_2$ reorganization within the H$_2$O-rich matrix, but the magnitude of the effect is still modulated by the underlying CO$_2$:H$_2$O composition. \textcolor{black}{A difference in slope between the two groups is expected: because CO scales with CO$_2$ within each group, the enhancement saturates at a lower CO$_2$ abundance in the higher CO/CO$_2$ group (dark green). The steep power-law dependence indicates that CO cannot compensate for a low CO$_2$ abundance: at $r_{\mathrm{CO_2}} \lesssim 0.17$ (dashed line), even the maximum enhancement of $1+\gamma = 4.3$ leaves the predicted segregation below $\sim$8\%. Experiments 14 and 15 fall at or below even the binary CO$_2$:H$_2$O baseline (dashed purple curve), and the model consequently overpredicts the extent to which CO enhances segregation in this regime.}

Comparing the two regimes in Figures \ref{fig:co_co2_seg_high} and Figure \ref{fig:3comp_constant_co} shows that CO$_2$ segregation can be enhanced in two ways. Segregation increases by an order of magnitude either by increasing the CO$_2$/H$_2$O ratio from $r_{\mathrm{CO_2}}\sim\textcolor{black}{0.16}$ to $0.22$ at a fixed CO/CO$_2$ ratio, or by increasing the CO/H$_2$O ratio from $r_{\mathrm{CO}}\sim0$ to \textcolor{black}{0.35} while maintaining a nearly constant CO$_2$/H$_2$O ratio of $r_{\mathrm{CO_2}}\sim0.19$. When both the CO$_2$/H$_2$O ratio and the CO/CO$_2$ ratio are low, the extent of segregation remains small, with $SS_{\mathrm{seg}}$ typically $<5$\% for mixtures with $r_{\mathrm{CO_2}}\sim\textcolor{black}{0.16}$--0.18 and CO/CO$_2<1.5$. These results demonstrate that CO$_2$ segregation is sensitive to both the CO$_2$ abundance and the presence of additional volatile species, underscoring the importance of chemically mixed ice mantles when assessing CO$_2$ segregation in astrophysical environments.

\subsection{Temperature Dependence} \label{sub_temp}
In addition to characterizing segregation as a function of ice composition, we also examined the effect of temperature on segregation. For each experiment, the ice was deposited at 15 K, annealed to a target temperature between 60 and 72 K, and then held at that temperature for \textcolor{black}{110 min}. The steady state (SS) segregation values are determined from curve fitting all the IR spectra (Figure~\ref{fig:CO2_curve_fit}) recorded during the two hour hold at each temperature. The CO:CO$_2$:H$_2$O ratios in these experiments are $\sim$\textcolor{black}{27:24:100} (see Experiments \textcolor{black}{$\#25-32$} in Table \ref{tab:exp_summary}). 

We focus on SS segregation fraction since it reflects the maximum extent of segregation accessible after annealing to a specific temperature. The absolute value of SS depends on both temperature and ice composition: composition sets the theoretical ceiling $S_{\max}$, while temperature determines which diffusion barriers are thermally surmountable and thus what fraction of $S_{\max}$ is reached. To isolate the temperature dependence from compositional variation between experiments, we normalize SS by $S_{\max}$ predicted from each experiment's ice composition using the combined model (Equation~\ref{eqn_co_enhancement}) and the previous fit parameters (B, $\beta$, $\gamma$, and $K_{\mathrm{CO}}$). 

\begin{figure}
\textcolor{black}{\plotone{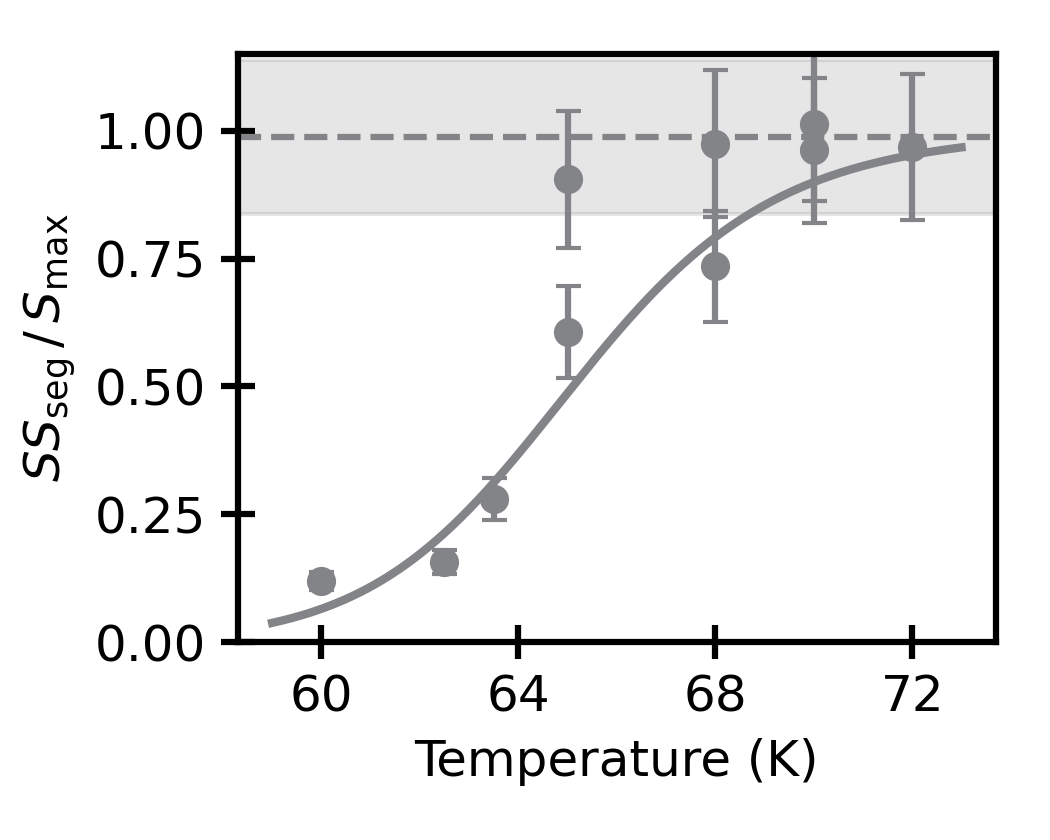}}
\caption{Normalized segregation ($SS_{\rm seg}/S_{\rm max}$) of CO$_2$ in CO:CO$_2$:H$_2$O ices as a function of annealing temperature, where $S_{\rm max}$ is the predicted maximum segregation for each experiment's ice composition from the CO$_2$:H$_2$O power-law and CO-enhancement model (Equation \ref{eqn_co_enhancement}) Segregation increases from \textcolor{black}{$\sim$12\%} of the predicted maximum at 60~K to near-saturation at 72~K. \textcolor{black}{The solid line shows the fit of Equation~\ref{eqn_temp} to the normalized values, the dashed line indicates the mean normalized segregation at 70~K, and the shaded region gives the \textcolor{black}{17}\% relative uncertainty on that mean.}}

\label{fig:temp_seg}
\end{figure}

As shown in Figure~\ref{fig:temp_seg}, the normalized steady-state segregation fraction increases steeply with temperature, rising by a factor of $\sim$\textcolor{black}{3} between 63 K and 68 K before approaching a plateau near $S_{\rm ss}/S_{\rm max} \approx \textcolor{black}{1.0}$ at 70--72~K. \textcolor{black}{The normalized segregation at 72~K \textcolor{black}{(0.97)} is indistinguishable from the mean at 70~K \textcolor{black}{(0.99)}, indicating that little additional segregation is accessible above 70~K. This is supported by the competition between diffusion and desorption identified by \citet{he_12_2018} whereby the faster \ch{CO2} diffusion at higher temperature is offset by increasing loss of \ch{CO2} from the ice.} This trend is consistent with thermally activated diffusion. We model the temperature-dependent normalized segregation using Equation~\ref{eqn_temp}. The sigmoid form combines thermally activated diffusion with a distribution of diffusion barriers: at a given temperature, CO$_2$ molecules have sufficient thermal energy to overcome barriers up to $E_a \sim k_BT_a$, and the fraction of surmountable barriers follows a logistic function in $1/T$. $S{_{max}}$ is fixed by the ice composition using the model (Equation~\ref{eqn_co_enhancement}), $T_{1/2}$ is the temperature at which $S_{\mathrm{ss}} = S_{\max}/2$, and $T_a = E_a/k_B$ is the effective activation temperature in K. $E_a$ is the effective activation energy for segregation and $T$ is the annealing temperature.

\begin{equation}
\frac{S_{\mathrm{ss}}(T)}{S_{\max}(x_{\mathrm{CO_2}},\, x_{\mathrm{CO}})}
=
\frac{1}
{1+\exp\left[
T_a
\left(\frac{1}{T}-\frac{1}{T_{1/2}}\right)
\right]}
\label{eqn_temp}
\end{equation}

Fitting the normalized steady-state segregation to Equation~\ref{eqn_temp}, with $S_{\max}$ fixed from the ice composition (Equation~\ref{eqn_co_enhancement}), yields \textcolor{black}{$T_{1/2}=65.1\pm0.3$~K and $T_a=2042\pm232$~K}, corresponding to an effective activation energy of \textcolor{black}{$E_a=0.18\pm0.02$eV}. \textcolor{black}{To determine any additional error from the normalization and varying ice composition, we refit Equation \ref{eqn_temp} to the unnormalized segregation values with $S_{\max}$ as a free parameter, which yields $T_{1/2}=64.3$~K and $E_a=0.16$~eV. Including this shift as a systematic uncertainty, we adopt $T_{1/2}=65\pm1$~K and $E_a=0.17\pm0.03$~eV.} %This activation energy is comparable to reported barriers for CO$_2$ diffusion on H$_2$O ice \citep{he_new_2024}, supporting bulk diffusion as the rate-limiting step.

\section{Discussion} \label{sec:Discussion}
\subsection{Comparison with Previous CO$_2$ Segregation Experiments}

\begin{figure}
\plotone{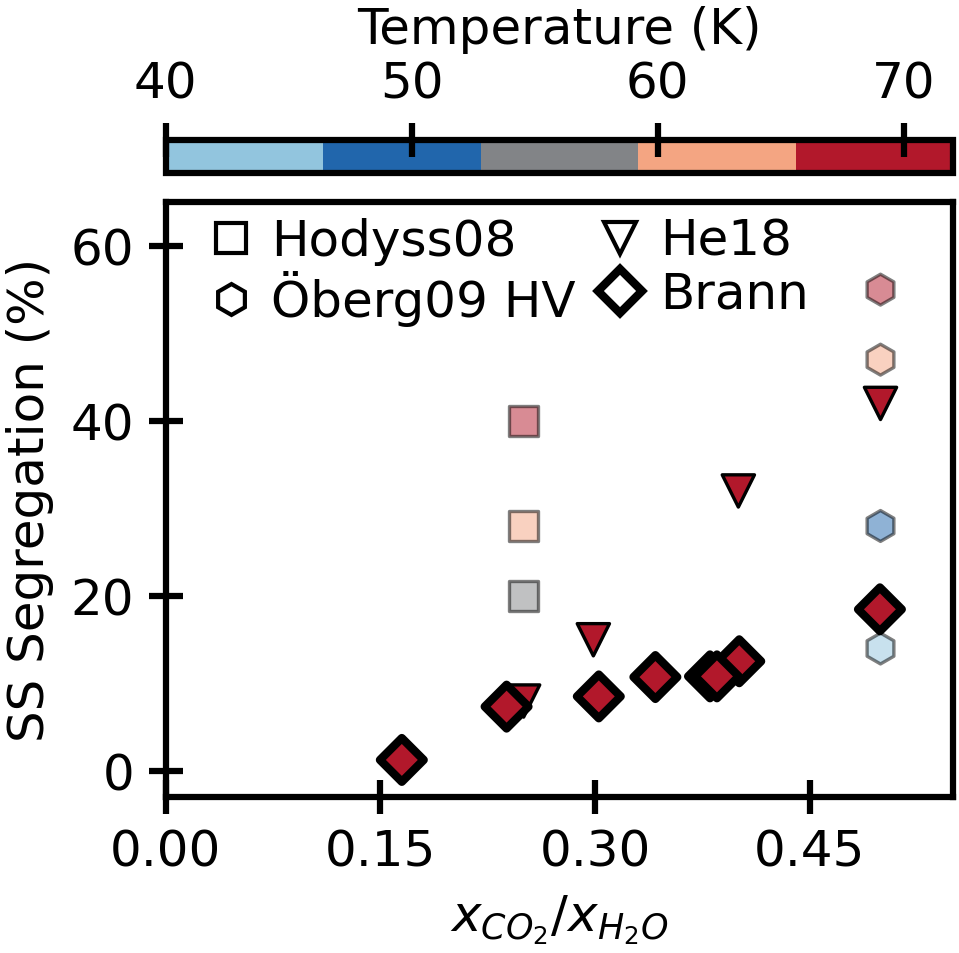}
\caption{Steady-state (SS) CO$_2$ segregation as a function of CO$_2$/H$_2$O ratio and temperature compared to previous studies \citep{hodyss_carbon_2008, oberg_quantification_2009, he_12_2018}. Our results (Brann, diamonds) show the closest agreement with He18 which also determined segregation from the $\nu_1+\nu_3$ combination mode. Hodyss08 and Öberg09 HV markers have reduced opacity to denote differences in analysis method and experimental conditions relative to this study.}
\label{fig:seg_compare}
\end{figure}

Figure~\ref{fig:seg_compare} compares CO$_2$ segregation measured in this study (Brann) with previous laboratory measurements from Hodyss08 \citep{hodyss_carbon_2008}, \"{O}berg09 HV \citep{oberg_quantification_2009}, and He18 \citep{he_12_2018}, spanning binary CO$_2$:H$_2$O mixtures from 1:2 to 1:7 and temperatures of 40 to 72~K. For all studies, as the CO$_2$/H$_2$O ratio increases, the extent of segregation increases; for a given composition higher temperatures lead to greater steady-state segregation. 

There are large discrepancies with both \"{O}berg09 HV \citep{oberg_quantification_2009} and Hodyss08 \citep{hodyss_carbon_2008}, which employed the $\nu_2$ bending mode and $\nu_3$ stretch, respectively, for analysis. An additional source of discrepancy may be that the Hodyss08 ices were substantially thicker ($\sim$2~$\mu$m), deposited rapidly ($\sim$1~$\mu$m~h$^{-1}$) at 15~K, and then warmed to 70~K at 1~K~min$^{-1}$, which may allow different morphological rearrangement and segregation behavior during annealing.

We find that the $\nu_1+\nu_3$ combination mode, used in both this study and He18, is preferable to the $\nu_2$ bending mode or additional CO$_2$ spectral features. The pure CO$_2$ components are more clearly resolved in this band, reducing the ambiguity inherent in decomposing overlapping Gaussian components. We therefore recommend that future segregation studies adopt the $\nu_1+\nu_3$ diagnostic where possible. Although analyzing a different combination band, such as the $2\nu_2+\nu_3$ mode, yields qualitatively similar segregation trends, the quantitative segregation fraction can differ by \textcolor{black}{$\sim$50\%} depending on which band is used (e.g., \textcolor{black}{13\% vs.\ 6\%} at steady state; Figure~\ref{fig:before_after}). This sensitivity to band choice and fit degeneracies is a plausible contributor to the discrepancies with Hodyss08 and \"{O}berg09 HV, both of which relied on less well-resolved bands, and likely impacted the precision of those earlier measurements as well.

Our steady-state segregation values most closely match those of He18, which employed the same $\nu_1+\nu_3$ combination mode analysis as our study \citep{he_12_2018}. \textcolor{black}{We note that our fiducial temperature of 70~K lies 2~K below the 72~K at which He18 measured their maximum segregation in binary mixtures. Because our normalized segregation has already reached $\sim$1.0 of its compositional ceiling at 70~K and is unchanged at 72~K, this offset is unlikely to contribute substantially to the remaining differences between the two studies.} \textcolor{black}{Our binary results are also consistent with He18 at low CO$_2$ abundance. At CO$_2$:H$_2$O = 16:100, we measure 1.3\% segregation, which is near our detection limit ($\sim$1\%) and not clearly distinguishable from zero, while segregation is clearly detected from 24:100 upward. He18 report a degree of crystallinity that is almost zero below 23:100, although small amounts (1--3\%) may fall below their detection limit. A direct comparison of the onset is further limited by how the two studies determine composition: He18 derive mixing ratios from ion-gauge deposition pressures, whereas we use IR band strengths. Regardless, we consider both studies consistent with segregation becoming significant between CO$_2$:H$_2$O $\approx$ 16:100 and 24:100. The general agreement in magnitude above this range nonetheless suggests that the $\nu_1+\nu_3$ mode is a reproducible diagnostic.}

\subsection{Segregation Mechanism} \label{subsec:mechanism}
We first consider the binary CO$_2$:H$_2$O system. At a basic level, CO$_2$ segregation is favored thermodynamically, since CO$_2$ molecules bind more strongly to other CO$_2$ molecules than to H$_2$O \citep{oberg_quantification_2009, he_diffusion_2017}, making CO$_2$-rich domains the lower energy configuration.  We assume CO$_2$ and H$_2$O are uniformly mixed at deposition at 15 K, supported by the absence of pure CO$_2$ IR spectral features (Figure~\ref{fig:before_after}). Segregation only proceeds upon thermal annealing, suggesting that CO$_2$ molecules require energy to overcome diffusion barriers and rearrange. The precise mechanism through which this rearrangement occurs, however, is less clear. 

The power-law dependence with  \textcolor{black}{$\beta \approx 2.3$}, experimentally constrained by our binary CO$_2$:H$_2$O data, \textcolor{black}{is close to the $\beta \approx 2$} observed by \citet{oberg_quantification_2009} and supports a nucleation process in which stable CO$_2$-rich domains require a local cluster of CO$_2$ molecules to form. \textcolor{black}{In a homogeneous mixture, the probability of two CO$_2$ molecules occupying adjacent sites scales with the CO$_2$ concentration squared, naturally producing an exponent near 2.} While this nucleation picture explains the observed power-law growth with concentration, it does not by itself predict a ceiling on the total extent of segregation in the binary CO$_2$:H$_2$O system. One possibility is a geometric limit, in which some CO$_2$ molecules are too isolated within the H$_2$O matrix to ever encounter enough CO$_2$ molecules and nucleate a pure CO$_2$ domain.

The ternary CO:CO$_2$:H$_2$O experiments provide additional constraints on both the diffusion kinetics and the role of the matrix environment. Our Arrhenius fit yields \textcolor{black}{$E_a = 0.17$} eV. \textcolor{black}{This value is greater than the 0.112 eV barrier for CO$_2$ surface diffusion on H$_2$O ice reported by \citet{he_new_2024} and the 0.093 eV segregation barrier in thin ices reported by \citet{oberg_quantification_2009}. One possibility is that our higher value is due to bulk in addition to surface diffusion.} The amorphous structure of the ice matrix introduces heterogeneity in the local diffusion environment. The sigmoid form of Equation~\ref{eqn_temp} reflects this as a distribution of diffusion barriers rather than a single barrier. The steep onset between 63 and 68~K reflects the temperature range over which the bulk of these barriers become surmountable. 

The enhancement of segregation by CO saturates rather than scaling indefinitely with abundance, which we capture with a Langmuir-like saturation function \citep{langmuirADSORPTIONGASESPLANE1918}. Our fit yields \textcolor{black}{$K_{\mathrm{CO}} = 0.11$}, indicating that only a small amount of CO is needed to modify most of the relevant trapping environments. Rather than uniformly lowering the diffusion barrier throughout the ice, we propose that CO acts locally: it lowers the barrier for CO$_2$ molecules with a CO neighbor by disrupting the H$_2$O--CO$_2$ interaction.  Additional CO then has diminishing impact once most trapped CO$_2$ molecules are already adjacent to a CO molecule. This picture is consistent with Figure~\ref{fig:co_co2_seg_high} where \textcolor{black}{segregation rises steeply up to $r_{\rm CO} \approx K_{\rm CO}$ and then levels off.} {\textcolor{black}{This mechanism requires that CO remain in the ice after annealing, and $\sim$40\% of the initial CO persists through the two-hour isothermal hold at 70 K. We note, however, that CO may increase \ch{CO2} segregation both while present in the matrix and after desorption, by leaving behind a more porous ice through which \ch{CO2} can more easily diffuse. We cannot isolate this structural contribution, but distillation alone is not sufficient. Ices annealed only into the CO desorption regime show no segregated \ch{CO2} component, indicating that thermal activation of \ch{CO2} diffusion above $\sim$63 K is also required.} In summary, we propose that the ice composition sets the ceiling on segregation, whether through the availability of CO$_2$ for nucleation or the presence of CO to locally lower diffusion barriers, while temperature determines what fraction of that ceiling is kinetically accessible.

\subsection{Astrophysical Implications}
The presence or absence of a pure CO$_2$ spectral signature toward protostars and background stars is often used to infer whether the surrounding ice has been thermally processed, resulting in ice segregation and distillation. Here we focus on the segregation pathway, demonstrating that CO$_2$ segregation depends strongly on the (1) initial CO$_2$ abundance, (2) local ice environment, and (3) temperature. First, sources with low CO$_2$ abundances ($r_{\mathrm{CO_2}} \lesssim 0.17$) may not segregate even if thermally processed, so the absence of a pure CO$_2$ spectral signature alone cannot rule out heating. Second, for typical ISM concentrations ($r_{\mathrm{CO_2}}\sim0.17$--0.22), modest changes in composition or the addition of volatile species such as CO can increase segregation by nearly an order of magnitude, so two sources with similar thermal histories can show dramatically different pure CO$_2$ fractions depending on their ice composition. Third, over the narrow temperature range of 60--72~K, segregation increases by a factor of four before reaching a plateau, so a significant detection of a pure CO$_2$ signature suggests the source has been heated above $\sim$63~K regardless of composition.

To illustrate how these effects combine in practice, we apply our segregation model (Equation~\ref{eqn_co_enhancement}) to CK~2, a quiescent background star in the Serpens molecular cloud with no protostellar heating. Using ice column densities derived from ground-based VLT/ISAAC CO observations \citep{pontoppidanVLTSpectroscopicSurvey2003} and Spitzer IRS CO$_2$ and H$_2$O measurements \citep{pontoppidan_c2d_2008}, we derive CO and CO$_2$ in the water-phase. The H$_2$O phase CO column density N(CO:H$_2$O) corresponds to the red component of the CO ice band and is calculated from Equation~4 in \citep{pontoppidanVLTSpectroscopicSurvey2003}:

\begin{equation*} N_{\mathrm{rc}} = 16.0\ \mathrm{cm}^{-1} 
\times \tau_{\mathrm{rc}} \times A_{\mathrm{rc}}^{-1} 
\end{equation*}

where $\tau_{\mathrm{rc}} = 0.40$ is the optical depth of the H$_2$O-phase CO component \citep{pontoppidanVLTSpectroscopicSurvey2003}, Table 3 and $A = 1.1 \times 10^{-17}$~cm~molecule$^{-1}$ is the band strength \citep{gerakines_infrared_1995}, giving $N(\mathrm{CO}\text{:}\mathrm{H_2O}) = 5.82 \times 10^{17}$~cm$^{-2}$. The CO$_2$ in the H$_2$O phase $N(\mathrm{CO_2}\text{:}\mathrm{H_2O})$ and H$_2$O column densities are taken directly from \citep{pontoppidan_c2d_2008}, Table 4: $N(\mathrm{CO_2}\text{:}\mathrm{H_2O}) = 9.02 \times 10^{17}$~cm$^{-2}$ and $N(\mathrm{H_2O}) = 35.7 \times 10^{17}$~cm$^{-2}$. The abundance ratios relative to H$_2$O are then:

\begin{equation*}
r_{\mathrm{CO_2}} = \frac{N(\mathrm{CO_2}\text{:}\mathrm{H_2O})}{N(\mathrm{H_2O})} = 0.25
\end{equation*}
\begin{equation*}
r_{\mathrm{CO}} = \frac{N(\mathrm{CO}\text{:}\mathrm{H_2O})}{N(\mathrm{H_2O})} = 0.16
\end{equation*}

Applying these to Equation~\ref{eqn_co_enhancement} with the best-fit parameters $B$, $\beta$, $\gamma$, and $K_{\mathrm{CO}}$ from our laboratory experiments we predict a maximum CO$_2$ segregation of \textcolor{black}{$\approx$12\%} for this composition. 

\textcolor{black}{\begin{equation*}SS_{\mathrm{seg}}= 1.05 \left( r_{\mathrm{CO_2}} \right)^{2.3} \left[ 1+ 3.3 \frac{r_{\mathrm{CO}}}{0.11+r_{\mathrm{CO}}} \right] \end{equation*}}

% \begin{equation*} SS_{\mathrm{seg}} = 4.5 \left( 0.25 \right)^{3.2} \left[ 1 + 2.9 \frac{0.16}{0.11 + 0.16} \right] \end{equation*}

\begin{equation*}SS_{\mathrm{seg}} \textcolor{black}{\approx 12\%} \end{equation*}

The \textcolor{black}{$SS_{\mathrm{seg}} = 12\%$} is the CO$_2$ segregation that CK~2 would be expected to reach if the CO:CO$_2$:H$_2$O ices were incorporated into a protostellar envelope and thermally processed above the $\sim$63~K threshold identified in Section~\ref{sub_temp}. \textcolor{black}{This value is an upper limit. First, it assumes complete processing. Second, the red component \citep{pontoppidanVLTSpectroscopicSurvey2003} traces CO in a polar ice matrix rather than specifically CO:H$_2$O, and \citet{cuppenCOIceMixed2011} found that CH$_3$OH-bearing mixtures reproduce the observed CO feature more closely. The adopted $r_{\mathrm{CO}}$ is therefore an upper limit on the CO mixed with H$_2$O. Comparing this ceiling with the pure CO$_2$ fractions observed toward low-mass protostars also requires care. Such observations are integrated along lines of sight with thermal gradients and therefore combine processed and unprocessed ice, and the observed pure CO$_2$ could also include contribution from distillation of the CO$_2$:CO component. Taking the pure CO$_2$ fraction of the H$_2$O-rich component alone, $N(\mathrm{pure})/[N(\mathrm{pure})+N(\mathrm{CO_2}\text{:}\mathrm{H_2O})]$, gives 0--47\% with a median of 10\% across the 56 sources of \citet{pontoppidan_c2d_2008}.} Assuming CK~2's ice composition is representative of the unprocessed initial conditions of protostellar ices, this predicted ceiling \textcolor{black}{is comparable to or greater than most of these values}, suggesting that segregation from an H$_2$O-rich matrix is a physically plausible contributor to the observed pure CO$_2$ features in this sample\textcolor{black}{, while the highest fractions require an additional contribution from distillation or segregation from additional ice phases}.

More generally, because $r_{\mathrm{CO_2}}$ and $r_{\mathrm{CO}}$ are directly observable quantities, this framework can be applied to any line of sight with measured ice column densities. For currently quiescent ices, such as CK~2, the model predicts the maximum CO$_2$ segregation that would result if the ice were later heated above a given temperature. Conversely, given the initial CO$_2$, CO, and H$_2$O abundances and the maximum temperature reached along the line of sight, Equations~\ref{eqn_co_enhancement} and \ref{eqn_temp} set an upper limit on the fraction of observed pure CO$_2$ in already-processed ices that could originate from segregation. These results demonstrate that the pure CO$_2$ signature reflects not only the thermal history of a source but also the local ice composition, providing a framework for interpreting pure CO$_2$ fractions across the full range of star-forming environments accessible to JWST.

\section{Conclusion} \label{sec:Conclusion}
We investigate CO$_2$ segregation from H$_2$O in uniformly mixed interstellar ice analogs. We find that CO$_2$ readily segregates into pure CO$_2$ domains upon heating above 63 K, but that the extent of segregation is strongly dependent on ice composition. From these studies, we conclude the following:
\begin{enumerate}
\item CO$_2$ segregation increases monotonically with CO$_2$ abundance and follows a power-law dependence on the CO$_2$:H$_2$O ratio.
\item At a given low CO$_2$ abundance (10-20$\%$), the addition of CO enhances CO$_2$ segregation relative to binary CO$_2$:H$_2$O ices, with the CO dependence described by a Langmuir-like saturation model. 
\item At a constant CO/CO$_2$ ratio in a CO:CO$_2$:H$_2$O ice, the steady-state segregation fraction increases with increasing CO$_2$ abundance. Together, the CO$_2$:H$_2$O power-law baseline and the Langmuir-like CO-enhancement model describe the observed CO$_2$ segregation behavior in ternary CO:CO$_2$:H$_2$O ice mixtures: \begin{equation*}SS_{\mathrm{seg}}=
B
\left(
\frac{x_{\mathrm{CO_2}}}{x_{\mathrm{H_2O}}}
\right)^{\beta}
\left[
1+
\gamma
\frac{r_{\mathrm{CO}}}{K_{\mathrm{CO}}+r_{\mathrm{CO}}}
\right] 
\end{equation*} 
The best-fit parameters are \textcolor{black}{$B = 1.05$, $\beta = 2.3$, $\gamma = 3.3$, and $K_{\mathrm{CO}} = 0.11$}.
\item The steady-state segregation fraction increases steeply with temperature between 63 and 72 K, indicating thermally activated diffusion over a distribution of barriers. Upon fitting an Arrhenius-type sigmoid (Equation \ref{eqn_temp}) there is an effective activation energy of \textcolor{black}{$E_a$ = 0.17} eV.
\item These results demonstrate that the amount of pure CO$_2$ ice originating from ice segregation reflects the combined effects of thermal history, initial CO$_2$ abundance, and volatile matrix composition. Our analytical model predicts steady-state CO$_2$ segregation as a function of both ice composition and temperature. This provides a framework to predict the thermal evolution of ice mantles under a given set of conditions, and to translate JWST observations of pure CO$_2$ fractions into constraints on their thermal and chemical history.
\end{enumerate}

%% Please use the acknowledgment and contribution environments. This will 
%% be anonomyized when the "anonymous" style option is used. 
\begin{acknowledgements}
This work was supported by a grant from the Simons Foundation (686302, K.I.Ö.).
\end{acknowledgements}

% \software{astropy \citep{2013A&A...558A..33A,2018AJ....156..123A,2022ApJ...935..167A},  
%           Cloudy \citep{2013RMxAA..49..137F}, 
%           Source Extractor \citep{1996A&AS..117..393B}
%           }

%\clearpage
\appendix
\textcolor{black}{\section{Effective Band Strengths } \label{appendix:band_strengths}} 

\textcolor{black}{The effective band strengths are the pure-ice values of Table~\ref{tab:band_strengths} ($^{13}$CO 1.33, CO$_2$ 11.0, and H$_2$O 22.0 $\times10^{-17}$ cm molecule$^{-1}$) scaled by linear fits to the mixed-to-pure ratios $A'_{\rm mix}/A'_{\rm pure}$ of \citet{mateInfraredOpticalConstants2025}. Because these ratios depend on the composition being derived, we solve for each experiment’s composition self-consistently (Section~\ref{sec:methods}). \citet{mateInfraredOpticalConstants2025} find the H$_2$O stretch and CO$_2$ $\nu_3$ insensitive to CO, so we fit their binary and ternary mixtures together as functions of CO$_2$:H$_2$O only. For the $^{13}$CO$_2$:H$_2$O experiment, we adopt the $^{12}$CO$_2$ pure-ice band strength and their $^{13}$CO$_2$ $\nu_3$ mixture ratios. For $^{13}$CO, we fit their $^{12}$CO ratios as a linear function of CO$_2$:H$_2$O and CO:H$_2$O, assuming the same fractional change for the $^{13}$C isotopologue, and extrapolate linearly below CO:H$_2$O = 20:100. Experiment 1 is pure CO$_2$ and is not corrected. Each mixed-to-pure ratio carries the $\sim$7\% uncertainty estimated by \citet{mateInfraredOpticalConstants2025}, but since this is uncertainty is common to all experiments, it mainly affects the amplitude $B$ rather than the exponent $\beta$.}

\begin{deluxetable}{l c c c c c} [h]
\tabletypesize{\scriptsize}
\label{tab:band_strengths_exp}
\tablewidth{0pt}
\tablecaption{\textcolor{black}{Effective Band Strengths Used for Each Experiment}}
\tablehead{
\colhead{Experiment} &
\colhead{Composition} &
\colhead{Ratio} &
\colhead{$A_{^{13}\mathrm{CO}}$} &
\colhead{$A_{\mathrm{CO_2}}$} &
\colhead{$A_{\mathrm{H_2O}}$} \\
\colhead{} &
\colhead{} &
\colhead{} &
\colhead{($10^{-17}$ cm molecule$^{-1}$)} &
\colhead{($10^{-17}$ cm molecule$^{-1}$)} &
\colhead{($10^{-17}$ cm molecule$^{-1}$)}
}
\startdata
\textcolor{black}{1} & \textcolor{black}{CO$_2$} & \textcolor{black}{100} & \textcolor{black}{--} & \textcolor{black}{11.00} & \textcolor{black}{--} \\
\hline
\textcolor{black}{2} & \textcolor{black}{CO$_2$:H$_2$O} & \textcolor{black}{16:100} & \textcolor{black}{--} & \textcolor{black}{9.65} & \textcolor{black}{19.5} \\
\textcolor{black}{3} & \textcolor{black}{CO$_2$:H$_2$O} & \textcolor{black}{24:100} & \textcolor{black}{--} & \textcolor{black}{9.88} & \textcolor{black}{19.1} \\
\textcolor{black}{4} & \textcolor{black}{CO$_2$:H$_2$O} & \textcolor{black}{30:100} & \textcolor{black}{--} & \textcolor{black}{10.09} & \textcolor{black}{18.8} \\
\textcolor{black}{5} & \textcolor{black}{CO$_2$:H$_2$O} & \textcolor{black}{34:100} & \textcolor{black}{--} & \textcolor{black}{10.22} & \textcolor{black}{18.6} \\
\textcolor{black}{6} & \textcolor{black}{CO$_2$:H$_2$O} & \textcolor{black}{38:100} & \textcolor{black}{--} & \textcolor{black}{10.35} & \textcolor{black}{18.4} \\
\textcolor{black}{7} & \textcolor{black}{CO$_2$:H$_2$O} & \textcolor{black}{39:100} & \textcolor{black}{--} & \textcolor{black}{10.36} & \textcolor{black}{18.3} \\
\textcolor{black}{8} & \textcolor{black}{CO$_2$:H$_2$O} & \textcolor{black}{40:100} & \textcolor{black}{--} & \textcolor{black}{10.41} & \textcolor{black}{18.3} \\
\textcolor{black}{9} & \textcolor{black}{CO$_2$:H$_2$O} & \textcolor{black}{52:100} & \textcolor{black}{--} & \textcolor{black}{10.80} & \textcolor{black}{17.6} \\
\textcolor{black}{10} & \textcolor{black}{$^{13}$CO$_2$:H$_2$O$^{1}$} & \textcolor{black}{50:100} & \textcolor{black}{--} & \textcolor{black}{10.01} & \textcolor{black}{17.7} \\
\hline
\textcolor{black}{11} & \textcolor{black}{$^{13}$CO:CO$_2$:H$_2$O} & \textcolor{black}{21:16:100} & \textcolor{black}{1.21} & \textcolor{black}{9.61} & \textcolor{black}{19.6} \\
\textcolor{black}{12} & \textcolor{black}{$^{13}$CO:CO$_2$:H$_2$O} & \textcolor{black}{22:17:100} & \textcolor{black}{1.22} & \textcolor{black}{9.68} & \textcolor{black}{19.5} \\
\textcolor{black}{13} & \textcolor{black}{$^{13}$CO:CO$_2$:H$_2$O} & \textcolor{black}{22:17:100} & \textcolor{black}{1.22} & \textcolor{black}{9.68} & \textcolor{black}{19.5} \\
\textcolor{black}{14} & \textcolor{black}{$^{13}$CO:CO$_2$:H$_2$O} & \textcolor{black}{15:17:100} & \textcolor{black}{1.17} & \textcolor{black}{9.65} & \textcolor{black}{19.5} \\
\textcolor{black}{15} & \textcolor{black}{$^{13}$CO:CO$_2$:H$_2$O} & \textcolor{black}{15:18:100} & \textcolor{black}{1.18} & \textcolor{black}{9.69} & \textcolor{black}{19.5} \\
\textcolor{black}{16} & \textcolor{black}{$^{13}$CO:CO$_2$:H$_2$O} & \textcolor{black}{23:18:100} & \textcolor{black}{1.23} & \textcolor{black}{9.69} & \textcolor{black}{19.5} \\
\textcolor{black}{17} & \textcolor{black}{$^{13}$CO:CO$_2$:H$_2$O} & \textcolor{black}{35:18:100} & \textcolor{black}{1.31} & \textcolor{black}{9.71} & \textcolor{black}{19.4} \\
\textcolor{black}{18$^*$} & \textcolor{black}{$^{13}$CO:CO$_2$:H$_2$O} & \textcolor{black}{23:19:100} & \textcolor{black}{1.24} & \textcolor{black}{9.74} & \textcolor{black}{19.4} \\
\textcolor{black}{19$^*$} & \textcolor{black}{$^{13}$CO:CO$_2$:H$_2$O} & \textcolor{black}{26:19:100} & \textcolor{black}{1.25} & \textcolor{black}{9.72} & \textcolor{black}{19.4} \\
\textcolor{black}{20} & \textcolor{black}{$^{13}$CO:CO$_2$:H$_2$O} & \textcolor{black}{4:19:100} & \textcolor{black}{1.11} & \textcolor{black}{9.74} & \textcolor{black}{19.4} \\
\textcolor{black}{21} & \textcolor{black}{$^{13}$CO:CO$_2$:H$_2$O} & \textcolor{black}{11:20:100} & \textcolor{black}{1.15} & \textcolor{black}{9.75} & \textcolor{black}{19.4} \\
\textcolor{black}{22$^*$} & \textcolor{black}{$^{13}$CO:CO$_2$:H$_2$O} & \textcolor{black}{24:20:100} & \textcolor{black}{1.24} & \textcolor{black}{9.75} & \textcolor{black}{19.4} \\
\textcolor{black}{23} & \textcolor{black}{$^{13}$CO:CO$_2$:H$_2$O} & \textcolor{black}{19:21:100} & \textcolor{black}{1.21} & \textcolor{black}{9.81} & \textcolor{black}{19.3} \\
\textcolor{black}{24} & \textcolor{black}{$^{13}$CO:CO$_2$:H$_2$O} & \textcolor{black}{27:22:100} & \textcolor{black}{1.27} & \textcolor{black}{9.82} & \textcolor{black}{19.2} \\
\hline
\textcolor{black}{25} & \textcolor{black}{$^{13}$CO:CO$_2$:H$_2$O} & \textcolor{black}{28:25:100} & \textcolor{black}{1.28} & \textcolor{black}{9.92} & \textcolor{black}{19.1} \\
\textcolor{black}{26} & \textcolor{black}{$^{13}$CO:CO$_2$:H$_2$O} & \textcolor{black}{28:25:100} & \textcolor{black}{1.28} & \textcolor{black}{9.93} & \textcolor{black}{19.1} \\
\textcolor{black}{27} & \textcolor{black}{$^{13}$CO:CO$_2$:H$_2$O} & \textcolor{black}{27:24:100} & \textcolor{black}{1.28} & \textcolor{black}{9.90} & \textcolor{black}{19.1} \\
\textcolor{black}{28} & \textcolor{black}{$^{13}$CO:CO$_2$:H$_2$O} & \textcolor{black}{27:22:100} & \textcolor{black}{1.27} & \textcolor{black}{9.84} & \textcolor{black}{19.2} \\
\textcolor{black}{29} & \textcolor{black}{$^{13}$CO:CO$_2$:H$_2$O} & \textcolor{black}{29:26:100} & \textcolor{black}{1.29} & \textcolor{black}{9.96} & \textcolor{black}{19.0} \\
\textcolor{black}{30} & \textcolor{black}{$^{13}$CO:CO$_2$:H$_2$O} & \textcolor{black}{27:23:100} & \textcolor{black}{1.27} & \textcolor{black}{9.86} & \textcolor{black}{19.2} \\
\textcolor{black}{31} & \textcolor{black}{$^{13}$CO:CO$_2$:H$_2$O} & \textcolor{black}{26:22:100} & \textcolor{black}{1.26} & \textcolor{black}{9.84} & \textcolor{black}{19.2} \\
\textcolor{black}{32} & \textcolor{black}{$^{13}$CO:CO$_2$:H$_2$O} & \textcolor{black}{27:20:100} & \textcolor{black}{1.26} & \textcolor{black}{9.77} & \textcolor{black}{19.3} \\
\enddata
% \tablecomments{\textcolor{black}{}}
%\tablenotetext{1}{\textcolor{black}{}}
\end{deluxetable}

\clearpage
\textcolor{black}{\section{Fiducial CO$_2$:H$_2$O Experiments} \label{appendix:fid_co2_h2o}}

\textcolor{black}{Figure \ref{fig:appendix_binary} shows the segregation at 70 as a function of time (a) and $x_{\mathrm{CO_2}}/x_{\mathrm{H_2O}}$ (b) for the three fiducial CO$_2$:H$_2$O experiments 6,7,8. The experiments have an average CO$_2$:H$_2$O of 39:100. The average segregation is a 11\% with a standard deviation of 1.3\%. We combine this 12\% scatter in quadrature with the 7\% uncertainty from assuming equal $\nu_1+\nu_3$ band strengths for segregated and mixed CO$_2$, giving a 14\% relative uncertainty on all binary segregation values.}

\begin{figure*} [h]
\centering
\includegraphics[width=0.72\textwidth]{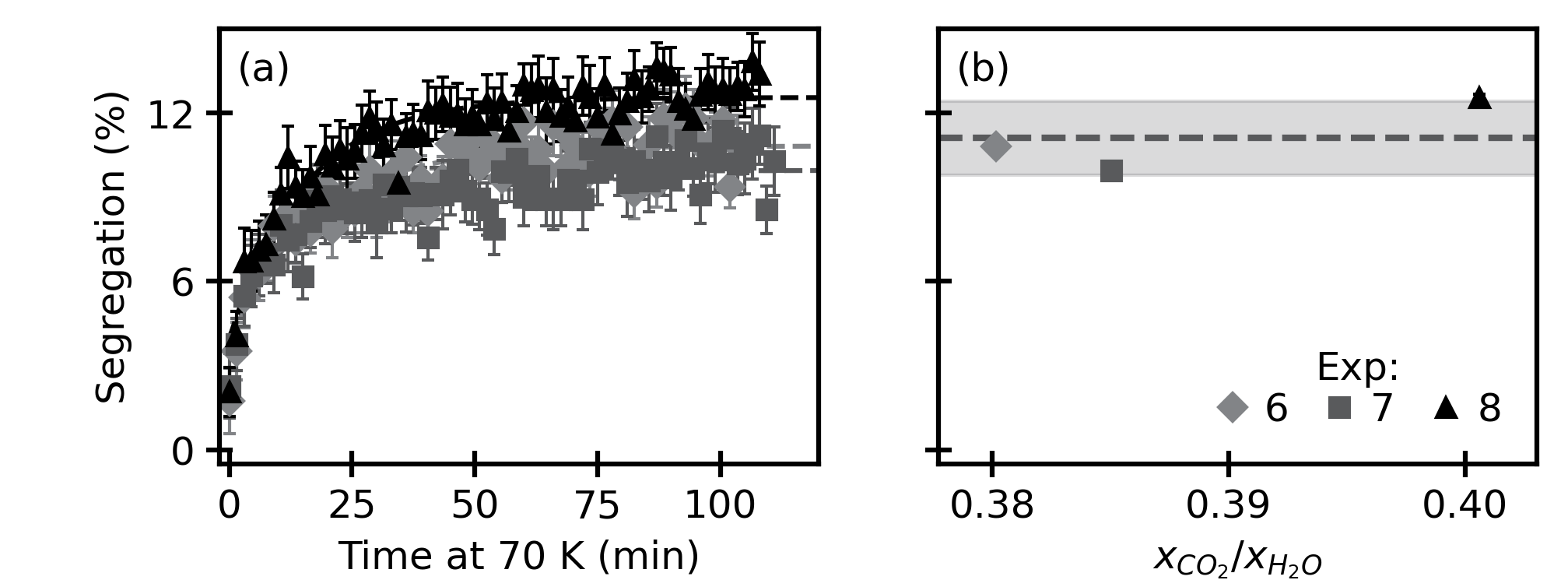}
\caption{\textcolor{black}{Steady state (SS) segregation of the three fiducial binary CO$_2$:H$_2$O experiments (6,7,8) (a) and as a function of $x_{\mathrm{CO_2}}/x_{\mathrm{H_2O}}$ (b) at 70 K. Experiments 6,7,8 have CO$_2$:H$_2$O ratios of $\sim$ 39:100 and an average segregation of 11\%.}}
\label{fig:appendix_binary}
\end{figure*}

\pagebreak
\section{Fiducial CO:CO$_2$:H$_2$O Experiments} \label{appendix:fid}
Figure \ref{fig:appendix_curve_fit} shows the segregation at 70 K as a function of time measured in the six \textcolor{black}{CO:CO$_2$:H$_2$O} fiducial experiments, grouped as experiments \textcolor{black}{12, 13, and 16} (a) and experiments \textcolor{black}{18, 19, and 22} (b). Experiments \textcolor{black}{12, 13, and 16} (green) have CO$_2$:H$_2$O ratios of $\sim$\textcolor{black}{17--18:100} and CO:H$_2$O ratios of $\sim$\textcolor{black}{22--23:100}. Experiments \textcolor{black}{18, 19, and 22} (purple) have CO$_2$:H$_2$O ratios of $\sim$19--20:100 and CO:H$_2$O ratios of $\sim$\textcolor{black}{23--26:100}. Figure~\ref{fig:appendix_fid} shows the steady state (SS) segregation in experiments \textcolor{black}{12, 13, and 16} (green) and experiments \textcolor{black}{18, 19, and 22} (purple), as a function of (a) $x_{\mathrm{CO_2}}/x_{\mathrm{H_2O}}$, (b) $x_{\mathrm{CO}}/x_{\mathrm{H_2O}}$, and (c) $x_{\mathrm{CO}}/x_{\mathrm{CO_2}}$. The average segregation among experiments \textcolor{black}{12, 13, and 16} is 4.4\%, with a standard deviation of 0.9\% \textcolor{black}{(21\% relative)}. The average segregation among experiments \textcolor{black}{18, 19, and 22} is 6.6\%, with a standard deviation of 0.5\% \textcolor{black}{(8\% relative)}. We therefore adopt \textcolor{black}{the mean of the two, a 15\% relative uncertainty from run-to-run scatter, on all ternary segregation values. We combine this in quadrature with the 7\% uncertainty from assuming equal $\nu_1+\nu_3$ band strengths for segregated and mixed CO$_2$ (Table~\ref{tab:exp_summary}, note 2), giving a 17\% relative uncertainty.}}

\begin{figure*} [h]
\centering
\includegraphics[width=0.72\textwidth]{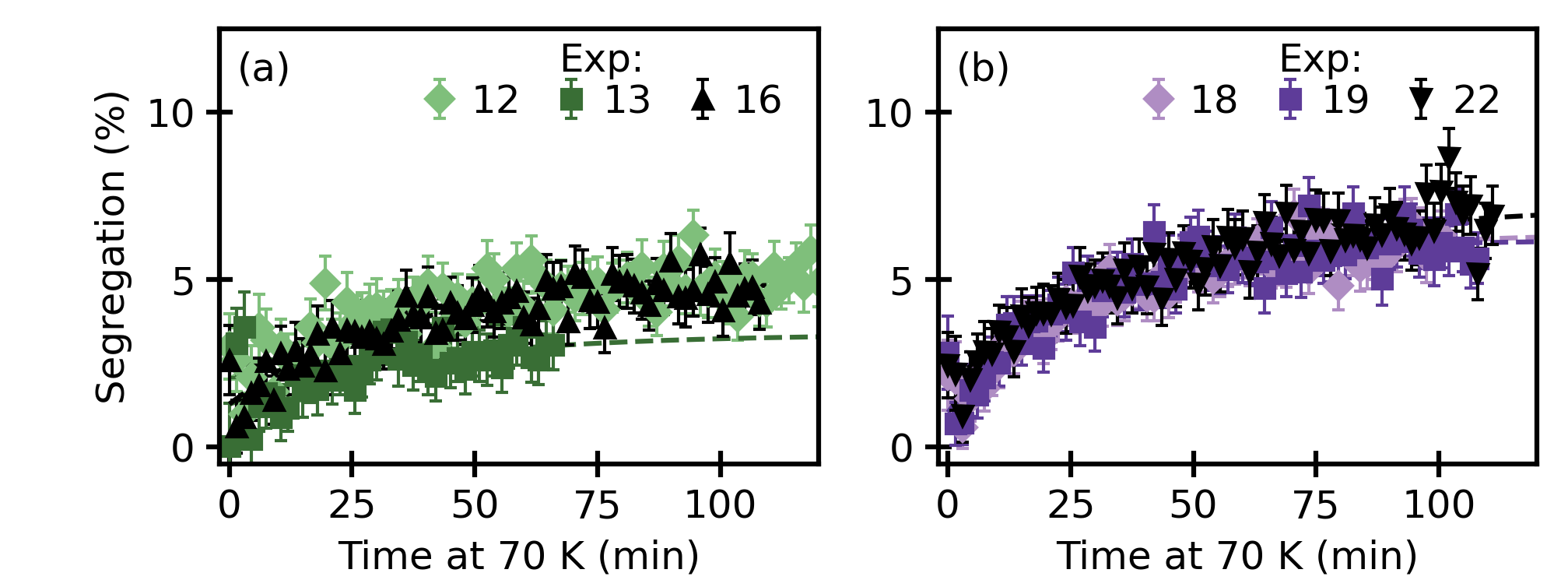}
\caption{Steady state (SS) segregation of the six fiducial experiments (\textcolor{black}{12,13, 16} (a) and \textcolor{black}{18,19,22} (b)) at 70 K. Experiments \textcolor{black}{12,13, 16} (left, green) have CO:CO$_2$:H$_2$O ratios of $\sim$\textcolor{black}{22:17:100} while Experiments \textcolor{black}{18,19,22} (right, purple) have CO:CO$_2$:H$_2$O ratios of $\sim$\textcolor{black}{24:19:100}.}
\label{fig:appendix_curve_fit}
\end{figure*}

\begin{figure}[h]
\plotone{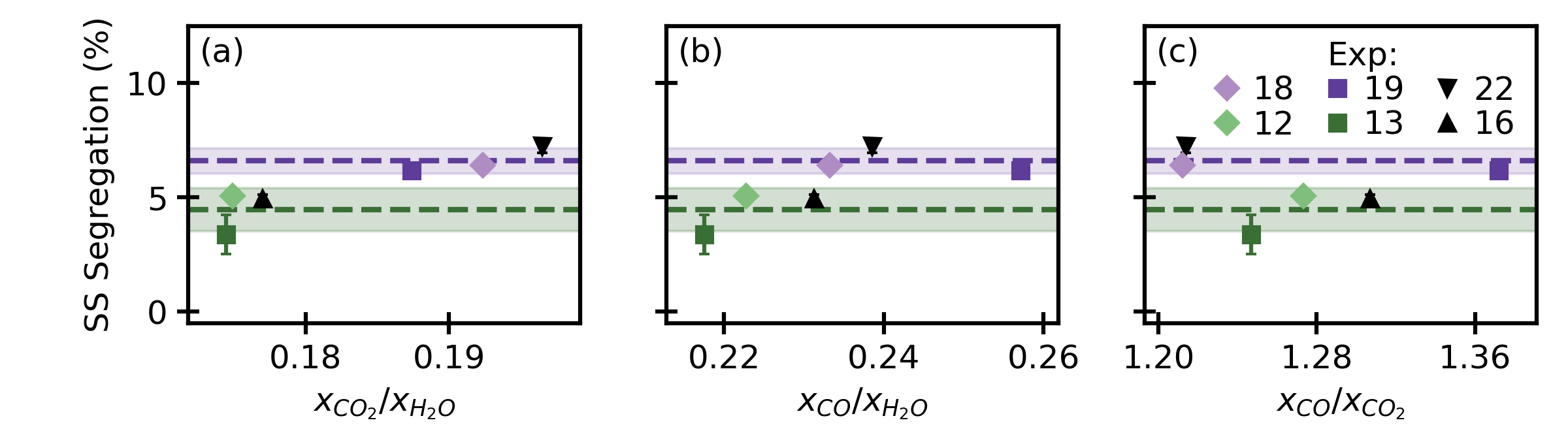}
\caption{Segregation of the six fiducial experiments \textcolor{black}{(12,13,16 and 18,19,22)} as a function of (a) $x_{\mathrm{CO_2}}/x_{\mathrm{H_2O}}$, (b) $x_{\mathrm{CO}}/x_{\mathrm{H_2O}}$, and (c) $x_{\mathrm{CO}}/x_{\mathrm{CO_2}}$. Experiments \textcolor{black}{12,13,16} (green) have CO:CO$_2$:H$_2$O ratios of $\sim$\textcolor{black}{22:17:100} while Experiments \textcolor{black}{18,19,22} (purple) have CO:CO$_2$:H$_2$O ratios of $\sim$\textcolor{black}{24:19:100}. The relative uncertainty of \textcolor{black}{15}\% is taken from averaging the uncertainty from each group (\textcolor{black}{18,19,22}: 8.4\% and \textcolor{black}{12,13,16}: 21\%)}
\label{fig:appendix_fid}
\end{figure}

\clearpage
\bibliography{references_old}{}
\bibliographystyle{aasjournalv7}



\end{document}